\documentclass[a4paper,11pt,onecolumn]{article}

\usepackage[T1]{fontenc}
\usepackage{lmodern}
\usepackage[margin=1in]{geometry}
\usepackage{amsmath,amssymb,mathtools,amsthm}
\usepackage{graphicx,booktabs,array}
\usepackage{enumitem,cite,needspace,placeins}
\usepackage{microtype}
\usepackage[hidelinks,bookmarksnumbered]{hyperref}
\usepackage[all]{hypcap}
\ifdefined\pdfglyphtounicode
  \InputIfFileExists{glyphtounicode-cmr.tex}{}{}
\fi
\hypersetup{
  pdftitle={Read Grouping and the Capacity of DNA Storage Channels},
  pdfauthor={Guanjin Qu, Zixin Zhang, Huaming Wu},
  pdfsubject={Capacity of DNA storage channels},
  pdfkeywords={Channel capacity, DNA storage, random sampling, read grouping, synchronization errors}
}

\setlist[enumerate]{leftmargin=2.1em,itemsep=2pt,topsep=4pt,parsep=0pt}

\newtheorem{theorem}{Theorem}
\newtheorem{lemma}{Lemma}
\newtheorem{proposition}{Proposition}
\newtheorem{corollary}{Corollary}
\theoremstyle{definition}
\newtheorem{example}{Example}

\newcommand{\Grp}{\mathsf G}
\newcommand{\Pool}{\mathsf P}
\newcommand{\Obs}{\mathsf D}
\newcommand{\CG}{C_{\Grp}}
\newcommand{\CP}{C_{\Pool}}
\newcommand{\CD}{C_{\Obs}}
\newcommand{\X}{\mathcal X}

\newcommand{\U}{\mathcal U}
\newcommand{\E}{\mathbb E}
\newcommand{\ind}{\mathbf 1}
\newcommand{\Var}{\operatorname{Var}}
\newcommand{\Pois}{\operatorname{Pois}}
\newcommand{\Bin}{\operatorname{Bin}}
\newcommand{\supp}{\operatorname{supp}}
\newcommand{\hg}{h_{\mathrm g}}
\newcommand{\NN}{\mathbf N}
\newcommand{\xx}{\mathbf x}
\newcommand{\Ee}{E_{\rm e}}
\newcommand{\Es}{E_{\rm s}}
\newcommand{\pstar}{P_{\rm s}^*}
\newcommand{\estar}{P_{\rm e}^*}

\title{Read Grouping and the Capacity of DNA Storage Channels}
\author{%
  Guanjin~Qu$^{1}$, Zixin~Zhang$^{1}$, and Huaming~Wu$^{1,2,*}$\\[3pt]
  \small $^{1}$Center for Applied Mathematics, Tianjin University, Tianjin, China\\
  \small $^{2}$State Key Laboratory of Synthetic Biology, Tianjin University, Tianjin, China\\
  \small $^{*}$Corresponding author: Huaming~Wu%
}
\date{}

\begin{document}

\maketitle

\begin{abstract}
We study how read grouping affects the capacity of DNA storage channels. The pooled decoder observes an unordered multiset of reads. The grouped decoder also knows which reads come from the same strand. Neither decoder knows the strand indices. We first consider a discrete memoryless read channel with independent and identically distributed read counts of finite mean. We determine the grouped and pooled capacities as the number of strands $M$ and the strand length $L$ tend to infinity with $(\log_2 M)/L\to r<\infty$. For a fixed input distribution, we bound the contribution of each read count to the pooled rate in two ways. A random coding argument shows that joint decoding without prior clustering achieves the expected minimum of the two bounds. Maximizing this expectation over the input distribution gives the pooled capacity. Grouping can strictly increase capacity even when both capacities are positive. Let $c_j$ denote the capacity with $j$ conditionally independent reads per input symbol. If $c_j>c_1$ for some $j$ that occurs with positive probability, the grouping gain is positive on a single open interval. Its unique maximum occurs at $r=c_1$, where the pooled capacity vanishes. If no such $j$ exists, the capacities coincide for all $r$. We extend the capacity formulas to channels with synchronization errors. At equal mean coverage, independent Poisson sampling and a fixed number of uniform draws with replacement give the same capacity. We identify the rate intervals on which fixing the total strictly increases the optimal error exponent below capacity and the optimal correct-decoding exponent~above~capacity.
\end{abstract}

{\small\noindent\textbf{Keywords:} Channel capacity, DNA storage, random sampling, read grouping, synchronization~errors.\par}

\section{Introduction}\label{sec:intro}

In DNA storage, an encoder distributes a file across a collection of strands. Sequencing returns an unordered multiset of noisy reads. The number of reads varies across strands~\cite{goldman,fountain,organick,character,bias,twin}. Some strands go unread, while others yield several reads. A common decoding procedure clusters reads by strand of origin~\cite{grad} and reconstructs a sequence from each cluster~\cite{trellis}. Some codes protect strand indices against errors to facilitate clustering~\cite{cluster}. Others allow the decoder to recover the indices and the data jointly~\cite{welter}.

Even when several groupings fit the same reads, redundancy across strands can allow the decoder to recover the file. To measure how much the correct grouping contributes to file recovery, we compare the capacities of two receivers. Both decode the file jointly from all reads, and neither knows the strand indices. The \emph{pooled} receiver observes the multiset of reads. The \emph{grouped} receiver also knows which reads came from the same strand. We call the increase in capacity due to this information the \emph{grouping gain}.

With one read per strand, every group is a singleton and the grouping gain is zero. Both receivers face the same uncertainty about the order of the strands. In the shuffling and sampling model of Heckel \emph{et al.}~\cite{isit17} and Shomorony and Heckel~\cite{sh}, the strand length grows logarithmically with the number of strands. The read alphabet therefore grows with the number of strands, whereas the permutation channel of Tang and Polyanskiy~\cite{tang} has a fixed alphabet. For one read per strand, Liu and Raviv~\cite{liu} determined the capacity under binary symmetric noise.

For repeated reads, Lenz \emph{et al.}~\cite{itw19} derived a capacity upper bound by giving the decoder a permuted source index for each read. They applied the same uniformly random permutation to all strand indices and kept it hidden from the decoder. The resulting labels identify reads from the same strand and thus convey precisely the grouping information considered here.

Levick \emph{et al.}~\cite{levick} studied capacity under binary erasures. Lenz \emph{et al.}~\cite{drawing} determined capacity under symmetric substitutions for a class of sampling laws. Section~\ref{sec:symmetric} compares their result with ours for uniform sampling with replacement and states the conditions on substitution probability and strand length. Weinberger and Merhav~\cite{wm} analyzed capacity and reliability under the same sampling law. Related work studied decoders that alternate between index decoding and decoding across strands~\cite{geno} and a model in which reads from the same strand share synthesis errors~\cite{goyal}.

For a general read-count distribution, Shomorony and Heckel~\cite{survey} conjectured a formula for the pooled capacity. It averages the capacities for fixed read counts, subtracts the rate loss due to the unknown strand order, and takes the positive part. Grouping can yield positive capacity when the pooled capacity is zero. It can also strictly increase capacity when both capacities are positive. Example~\ref{ex:double} illustrates both regimes for the same binary erasure channel.

To quantify this gain, we determine both capacities for a discrete memoryless read channel. We let the number of strands $M$ and the strand length $L$ tend to infinity with $(\log_2 M)/L\to r<\infty$. For the converse, fix $j\ge1$ and consider the strands read exactly $j$ times. Revealing their groups leaves one unknown permutation of the strands. Alternatively, we collect one read per strand in each of $j$ rounds and shuffle each round independently. Revealing the round labels then leaves $j$ unknown permutations. Removing the labels in either construction recovers the pooled output, so each construction gives an upper bound on the pooled rate.

For a fixed input distribution, which of the two bounds is tighter can depend on $j$. We therefore take the smaller bound for each $j$ before averaging over the read count. We show by random coding that joint decoding achieves this average without prior clustering. The key step is to use the discrete concavity of mutual information in the number of reads to reduce the minimization over all partitions to two extreme cases. These two cases correspond to a single group of \(j\) reads and \(j\) singleton groups, respectively, and yield the two bounds in the converse. Maximizing over the input distribution gives the pooled capacity. The two capacity formulas allow us to identify the interval of strictly positive grouping gain and to give necessary and sufficient conditions for the proposed averaging formula to hold. We also study how the allocation of reads affects capacity and extend the formulas to channels with synchronization~errors.

The read-count distribution also affects decoding reliability. Previous work has addressed coverage requirements~\cite{cover}, index coding~\cite{weinberger}, concatenated codes~\cite{ling}, and variable read budgets~\cite{variable}. Under independent Poisson sampling, the total number of reads fluctuates about its mean. Taking a fixed number of uniform draws with replacement eliminates these fluctuations. To isolate their effect, we compare the optimal error exponents below capacity and the optimal correct-decoding exponents above capacity at the same mean coverage.

\section{Notation and Channel Model}\label{sec:model}
\subsection{Notation}
All logarithms are to base $2$ unless denoted by $\ln$. We write $[m]=\{1,\ldots,m\}$ and $[0]=\varnothing$, and denote the set of probability distributions on a finite set $\X$ by $\mathcal P(\X)$. We use $\{\!\{\cdot\}\!\}$ for multisets and $\uplus$ for multiset union, which adds multiplicities. We count distinct occurrences of the same value separately.

\subsection{Channel Input and Output}

Let $\X$ be a finite input alphabet of size $q<\infty$, and write $\kappa=\log q$. The encoder maps each of $F$ equiprobable files to an $M\times L$ array $\xx=(x_1,\ldots,x_M)$. Row $i$ is the sequence $x_i\in\X^L$ written on strand $i$. The code may span all $ML$ positions. Even if two rows contain identical sequences, their reads belong to different groups. Let $W_{\rm f}\in[F]$ denote the file index.

Let $N_i$ be the number of reads of strand $i$. The vector of read counts $\NN=(N_1,\ldots,N_M)$ is independent of the file, and the total number of reads is $S=\sum_i N_i$. Unless otherwise stated, $N_1,\ldots,N_M$ are independent copies of a nonnegative integer-valued random variable $N$. Write
\[
 p_j=\Pr(N=j)\ (j\ge0),\quad \bar n=\E N<\infty,\quad m=1-p_0 .
\]
Here $\bar n$ is the mean coverage and $m$ is the probability that a strand is read at least once. If $m=0$, both channels have empty outputs and zero capacity. We henceforth assume $m>0$.

Conditional on $(\xx,\NN)$, all reads are independent. Read $\ell$ of strand $i$ has distribution $Y_{i,\ell}\sim W^{\otimes L}(\cdot\mid x_i)$, $\ell\in[N_i]$, where $W$ is a memoryless channel with a finite or countable output alphabet. Denote the multiset of reads of strand $i$ by $D_i$ and define
\begin{align}
 D_i&=\{\!\{Y_{i,\ell}:\ell\in[N_i]\}\!\},\\
 \mathcal Y_{\Grp}&=\{\!\{D_i:N_i>0\}\!\},\qquad
 \mathcal Y_{\Pool}=\biguplus_{i=1}^M D_i .\label{eq:observation}
\end{align}
The grouped output $\mathcal Y_{\Grp}$ consists of the nonempty read groups. The pooled output $\mathcal Y_{\Pool}$ retains only the reads and their multiplicities. For example, suppose that two strands yield two reads each and all four reads are distinct. There are three ways to pair them. The output $\mathcal Y_{\Grp}$ identifies the actual pairing, whereas $\mathcal Y_{\Pool}$ is consistent with all three. We write $\Grp$ and $\Pool$ for the grouped and pooled receivers, respectively. Both must recover $W_{\rm f}$ without knowing the strand indices or the order in which the reads were obtained.

\subsection{Achievable Rates and Mutual Information of Repeated Reads}

We measure the storage rate in bits per written symbol, $\log F/(ML)$. The denominator includes the space occupied by strands that are never read. Our main asymptotic regime is
\begin{equation}\label{eq:scaling}
 M,L\longrightarrow\infty,\qquad r_L=\frac{\log M}{L}\longrightarrow r\in[0,\infty).
\end{equation}
For receiver $\Obs\in\{\Grp,\Pool\}$, let $P_{\rm e}$ denote the average file error probability and $P_{\rm s}=1-P_{\rm e}$ the probability of correct decoding. A rate $R$ is achievable if there exists a sequence of codes with $P_{\rm e}\to0$ and $\liminf(\log F)/(ML)\ge R$. The capacity $\CD(r)$ is the supremum of achievable rates. At least half of the files have conditional error probability at most $2P_{\rm e}$. Retaining these files gives the same capacity under the maximal error criterion.

To quantify the information provided by $j$ reads of a strand, first consider one input symbol $X\sim P$. Given $X$, let $Y_1,Y_2,\ldots$ be independent outputs of $W$. For a fixed input law $P$, we call the sequence $u(P)$ of mutual informations its \emph{profile}. Specifically, let
\begin{align}
 u_0(P)&=0,\quad u_j(P)=I_j(P)=I(X;Y_1,\ldots,Y_j),\ j\ge1, \quad \U=\{u(P):P\in\mathcal P(\X)\}.\label{eq:profile}
\end{align}
For each $j$, the function $u_j(P)$ is continuous and concave in $P$. Even with a countable output alphabet, the finite range of $X$ ensures that $H(X\mid Y_1,\ldots,Y_j)$ is continuous in the joint distribution under total variation. Thus $\U$, the continuous image of the input probability simplex, is compact in the topology of coordinatewise convergence.

The information added by read $j$ is $d_j=u_j-u_{j-1}\ge0$. Expanding $I(X,Y_j;Y_{j+1}\mid Y_1,\ldots,Y_{j-1})$ in two orders and using the fact that the reads are conditionally independent and identically distributed given $X$ yields
\begin{equation}\label{eq:concavity}
 d_j-d_{j+1}=I(Y_j;Y_{j+1}\mid Y_1,\ldots,Y_{j-1})\ge0 .
\end{equation}
Thus $u_j$ is discretely concave in $j$. In particular, $u_j\le ju_1$. We use this property to derive the rate constraint for pooled reads.

\section{Capacity and Grouping Gain for Memoryless Read Channels}\label{sec:gain}
\subsection{Capacity Formulas}

Fix an input distribution and consider the contribution to the rate from strands with a given read count. Write $[a]_+=\max\{a,0\}$ and set $f_{\Obs,0}=0$. For $j\ge1$, define
\begin{align}
 f_{\Grp,j}(u,r)&=[u_j-r]_+,\label{eq:groupedbranch}\\
 f_{\Pool,j}(u,r)&=\min\{[u_j-r]_+,\,j[u_1-r]_+\}.\label{eq:branches}
\end{align}
Both functions do not decrease in $j$ and are bounded above by $\kappa$.

\begin{samepage}
\Needspace{4\baselineskip}
\begin{theorem}[Capacity under random coverage]\label{th:cap}
Under~\eqref{eq:scaling}, the grouped and pooled capacities are, respectively,
\begin{align}
 \CG(r)&=\max_{P}\sum_{j\ge1}p_j[I_j(P)-r]_+,\label{eq:capA}\\
 \CP(r)&=\max_{P}\sum_{j\ge1}p_j
 \min\{[I_j(P)-r]_+,\,j[I_1(P)-r]_+\}.\label{eq:capB}
\end{align}
For either receiver, $\liminf (\log F)/(ML)>\CD(r)$ implies $P_{\rm s}\le 2^{-\Omega(M)}$. The same conclusions hold for $\lfloor\lambda M\rfloor$ uniform draws with replacement from the $M$ strands, where $\lambda>0$ is fixed, upon setting $p_j=e^{-\lambda}\lambda^j/j!$.
\end{theorem}
\end{samepage}

The difference between the two formulas is the additional single-read constraint $j[I_1(P)-r]_+$ in~\eqref{eq:capB}. For strands read exactly $j$ times, independent permutations in successive rounds give this constraint, whereas keeping the reads grouped gives the bound $[I_j(P)-r]_+$. Which constraint is active can depend on $j$, so the minimum must be taken inside the sum. Encoding precedes sampling. The input distribution therefore cannot depend on the actual read count of a strand, and we maximize over $P$ after summing in both formulas. The two maximizing distributions need not coincide.

Truncating the sums at $K$ reduces each capacity by an amount between $0$ and $\kappa\Pr(N>K)$. The same upper bound thus applies to the absolute error in the grouping gain.

The formulas extend to a class of dependent sampling models described by the empirical proportions of strands with each read count. We prove the following corollary together with Theorem~\ref{th:cap} in Section~\ref{sec:proof}.

\begin{samepage}
\Needspace{4\baselineskip}
\begin{corollary}[Exchangeable read counts]\label{cor:dependent}
Suppose that $\NN$ is exchangeable, that $M^{-1}\sum_i\ind_{\{N_i=j\}}$ converges in probability to $p_j$ for each $j$, and that $\sum_jp_j=1$ and $S/M=O_{\Pr}(1)$. Then~\eqref{eq:capA} and~\eqref{eq:capB} still hold, and $P_{\rm s}\to0$ above capacity. If all $I_j$ have a common maximizing input distribution, the exchangeability assumption can be dropped.
\end{corollary}
\end{samepage}

\subsection{Range and Maximum of the Grouping Gain}
By~\eqref{eq:observation}, taking the multiset union of the groups in $\mathcal Y_{\Grp}$ gives $\mathcal Y_{\Pool}$. Hence, the grouping gain $\Delta(r)=\CG(r)-\CP(r)$ is nonnegative. We now use Theorem~\ref{th:cap} to precisely determine when it~is~positive.

Let $c_j$ be the maximum mutual information between an input symbol and $j$ reads of that symbol. Let $c_*$ be the supremum of $c_j$ over all $j\ge 1$ with $p_j>0$. To evaluate the rate obtained by keeping only groups of size at least $k$, we also define the tail probability $m_k$ and the corresponding maximum weighted mutual information $T_k$. Thus,
\begin{align}
 c_j&=\max_{u\in\U}u_j,\qquad
 c_*=\sup_{\{j\ge1:p_j>0\}}c_j,\nonumber\\
 m_k&=\Pr(N\ge k),\qquad
 T_k=\max_{u\in\U}\sum_{j\ge k}p_j u_j .\label{eq:tails}
\end{align}
Here $m_1=m$, and we adopt the convention $m_\infty=T_\infty=0$. Write $\mathcal O=\{u\in\U:\sum_{j\ge1}p_j u_j=T_1\}$. If $m_2=0$, every nonempty group is a singleton and the gain vanishes identically. In defining the thresholds below, assume $m_2>0$ and put $j_+=\min\{j\ge2:p_j>0\}$.

Subtracting $r$ for each strand read at least once gives the line $T_1-mr$. With grouping, omitting terms with small read counts can raise the rate above this line. With pooling, the single-read constraint can drive the rate below it. For $j\ge2$, the two terms $u_j-r$ and $j(u_1-r)$ coincide at the value of $r$ given by
\[
 J_j(u)=\frac{ju_1-u_j}{j-1}=u_1-\frac{u_j-u_1}{j-1}.
\]
Let $k$ range over the positive integers and $\infty$. Denote by $r_{\Grp}$ and $r_{\Pool}$ the thresholds at which the two capacity curves first depart from the line. Define
\begin{align}
 r_{\Grp}=\inf_{k:m_k<m}\frac{T_1-T_k}{m-m_k},\qquad
 r_{\Pool}=\max_{u\in\mathcal O}J_{j_+}(u),\qquad
 r_0=\min\{r_{\Grp},r_{\Pool}\}.\label{eq:gates}
\end{align}

\begin{samepage}
\Needspace{4\baselineskip}
\begin{theorem}[Strict gain and its maximum]\label{th:gap}
The grouped capacity is positive if and only if $r<c_*$, and the pooled capacity is positive if and only if $r<c_1$. If $c_*=c_1$, the two capacities coincide for every $r$. If $c_*>c_1$, then
\begin{equation}\label{eq:gainregion}
 \Delta(r)>0\quad\Longleftrightarrow\quad r_0<r<c_* .
\end{equation}
The gain is strictly increasing on $[r_0,c_1]$ and strictly decreasing on $[c_1,c_*]$. Its unique~maximum~is
\begin{equation}\label{eq:peak}
 \Delta(c_1)=\CG(c_1)=\max_{u\in\U}\sum_{j\ge1}p_j[u_j-c_1]_+.
\end{equation}
\end{theorem}
\end{samepage}
\begin{proof}
For $j\ge1$, we have $u_j\ge u_1$, so the pooled contribution is positive if and only if $u_1>r$. With grouping, a positive contribution for some read count with $p_j>0$ requires only that $u_j>r$. Optimizing over the input distribution gives the two positivity criteria. If $c_*=c_1$, any input attaining the single-read capacity satisfies $c_1=u_1\le u_j\le c_*=c_1$ for every positive read count in the support. Hence $\CG=\CP=m[c_1-r]_+$.

Assume henceforth that $c_*>c_1$ and first consider $0\le r\le c_1$. Removing the positive parts in~\eqref{eq:capB} leaves the maximum unchanged. Indeed, if $u_1\le r$, the resulting sum is nonpositive, whereas an input attaining the single-read capacity gives at least zero. If $u_1>r$, every term is already positive. Keeping only the first argument of the minimum gives the upper bound $T_1-mr$. For the grouped channel, the read counts satisfying $u_j>r$ form a tail of the positive integers. We can therefore optimize over the tail and the input distribution in turn. It~follows~that
\begin{equation}\label{eq:sandwich}
 \CP(r)\le T_1-mr\le \CG(r)
 =\max_{k\in\{1,2,\ldots,\infty\}}(T_k-m_k r).
\end{equation}
The right inequality is an equality exactly when $T_1-mr\ge T_k-m_kr$ for all $k$, equivalently $r\le r_{\Grp}$. Equality on the left holds exactly when some $u\in\mathcal O$ satisfies $u_j-r\le j(u_1-r)$ for every $j\ge2$ with $p_j>0$. Each such inequality is equivalent to $r\le J_j(u)$. By~\eqref{eq:concavity}, the secant slopes $(u_j-u_1)/(j-1)$ are nonincreasing in $j$. Hence $j_+=\min\{j\ge2:p_j>0\}$ gives the tightest constraint. The left inequality is therefore an equality exactly when $r\le r_{\Pool}$. On $[0,c_1]$ the two capacities coincide precisely for $r\le r_0$.

As a maximum of affine functions in~\eqref{eq:sandwich}, $\CG$ is convex. On $[0,c_1]$ the pooled objective without positive parts is a weighted sum of pointwise minima of functions jointly concave in $(P,r)$. Maximizing over $P$ in the input simplex preserves concavity in $r$. Thus $\CP$ is concave and $\Delta$ is convex on this interval, with $\Delta(0)=0$ and $\Delta(c_1)>0$. For $0<x<y\le c_1$, convexity gives $\Delta(x)\le(x/y)\Delta(y)$. Whenever $\Delta(y)>0$, this implies $\Delta(x)<\Delta(y)$.

For $r\ge c_1$, the gain equals $\CG$. If $c_1\le x<y<c_*$, evaluating the objective at $x$ with a distribution optimal at $y$ strictly increases every positive term. Since $\CG(c_*)=0$ and the Lipschitz constants of $\CG,\CP$ are bounded by $m,\bar n$, respectively, the claimed interval of strict gain and uniqueness of the maximizer follow.
\end{proof}

For $k\ge1$, an input attaining $c_k$ gives a lower bound on grouped capacity by retaining only groups of size at least $k$. Evaluating the pooled objective at a grouped-capacity maximizer gives an upper bound on the gain. Together with the peak value, these bounds yield
\begin{align}
 \CG(r)&\ge m_k[c_k-r]_+,\nonumber\\
 0\le\Delta(r)&\le\min\left\{(\bar n-m)r,\ \sum_{j\ge1}p_j(c_j-c_1)\right\}.
 \label{eq:bound}
\end{align}
Indeed, $u_j\le ju_1$ implies that the loss at read count $j\ge1$ is at most $(j-1)r$. The other upper bound follows from~\eqref{eq:peak}.

\subsection{Onset of the Gain With a Common Maximizing Input}\label{sec:symmetric}

If a single input distribution attains $c_j$ for every $j\ge 1$, then it attains both capacities because the rate contributions in~\eqref{eq:groupedbranch} and~\eqref{eq:branches} are nondecreasing in each coordinate of $u$. For example, suppose a group of permutations acts transitively on the input alphabet and each permutation can be realized by relabeling the outputs. Averaging an input distribution over this group gives the uniform distribution, which is optimal for every read count by concavity.

\begin{samepage}
\Needspace{4\baselineskip}
\begin{corollary}[Onset of the gain with a common maximizing input]\label{cor:common}
If one input distribution attains all $c_j$ and $c_*>c_1$, the left endpoint of the interval of strict gain is
\begin{equation}\label{eq:common}
 r_0=\frac{j_+c_1-c_{j_+}}{j_+-1}.
\end{equation}
In particular, if $p_2>0$, then $r_0=2c_1-c_2=I(Y_1;Y_2)$ under the common maximizing input.
\end{corollary}
\end{samepage}
\begin{proof}
For $r\le c_1$ and $j\ge2$, the difference between the two contributions is $(j-1)[r-J_j(c)]_+$, where $c=(c_j)_{j\ge0}$. Since $J_j(c)$ is nondecreasing, $j_+$ gives the smallest threshold for a positive difference. Taking $j=1$ in~\eqref{eq:concavity} gives the last identity.
\end{proof}

Under the hypotheses of Corollary~\ref{cor:common} with $p_2>0$, the threshold $r_0$ equals the common-input deficit of Weinberger and Merhav~\cite{wm} evaluated at the common maximizing input. If every strand is read $n\ge2$ times, the common maximizing input gives
\begin{equation}\label{eq:fixedn}
 \Delta(r)=\min\big\{[c_n-r]_+,\ (n-1)[r-J_n(c)]_+\big\}.
\end{equation}

Consider a $q$-ary symmetric channel with total substitution probability $\varepsilon$. Write $\mathcal H_q(x)=h_2(x)+x\log(q-1)$, where $h_2$ is the binary entropy function. Under the uniform input, the channel from $Y_1$ to $Y_2$ is also symmetric. Computing the probability $z$ that the two outputs differ gives, for $p_2>0$ and $c_*>c_1$,
\begin{align}
 z&=2\varepsilon-\frac{q}{q-1}\varepsilon^2,\qquad
 c_1=\log q-\mathcal H_q(\varepsilon),\qquad
 r_0=\log q-\mathcal H_q(z).\label{eq:qsc}
\end{align}
For uniform sampling with replacement, \cite[Th.~4]{drawing} uses $\beta=r/\log q$. In our notation its sufficient conditions are $0<\varepsilon<(q-1)/(2q)$ and $2r<\log q-\mathcal H_q(2\varepsilon)$. Then $z<2\varepsilon<(q-1)/q$, so $r<r_0$ and both capacities equal $\sum_jp_jc_j-mr$. Equation~\eqref{eq:qsc} gives the exact boundary of this region of equality.

\subsection{When the Weighted Average Gives the Capacity}\label{sec:conj}

In the independent sampling model of~\cite[Sec.~2.1]{survey}, shuffling and applying independent memoryless noise in either order give the same output distribution. That model is therefore equivalent to our pooled channel. With the identification $r=1/\beta$, the expression proposed in~\cite[p.~84, Conj.~1]{survey} is
\begin{equation}\label{eq:proposal}
 C_{\rm av}(r)=\left[\sum_{j\ge1}p_j c_j-mr\right]_+ .
\end{equation}
\begin{samepage}
\Needspace{4\baselineskip}
\begin{corollary}[Equality in the averaging bound]\label{cor:average}
For the channel of Theorem~\ref{th:cap}, we have $\CP\le C_{\rm av}$. If $C_{\rm av}>0$, equality holds if and only if there is a distribution $P$ such that for every $j\ge1$ with $p_j>0$,
\begin{equation}\label{eq:criter}
 I_j(P)=c_j,\qquad c_j-r\le j(I_1(P)-r).
\end{equation}
\end{corollary}
\end{samepage}
\begin{proof}
A positive pooled rate requires $I_1(P)>r$. For $j\ge1$, each contribution then satisfies $f_{\Pool,j}(u(P),r)\le I_j(P)-r\le c_j-r$. Summing gives the upper bound and hence equality when $C_{\rm av}=0$. If $C_{\rm av}>0$, the sum attains the bound only if both inequalities are tight at every positive count in the support. These are the two conditions in~\eqref{eq:criter}. Conversely, $C_{\rm av}>0$ implies $c_j>r$ for some count of positive probability. At that count~\eqref{eq:criter} forces $I_1(P)>r$, so substitution gives equality term by term.
\end{proof}

The encoder fixes the input law before sampling~\cite{wm}. When $C_{\rm av}>0$, attaining this bound requires one law that maximizes $I_j(P)$ for every $j\ge1$ with $p_j>0$. At that law, the single-read constraint must also hold at each such count. Appendix~\ref{app:cases} gives examples in which the two conditions fail separately. With a common maximizing input and $p_2>0$, we have $0<\CP<\CG=C_{\rm av}$ for $2c_1-c_2<r<c_1$.

Weinberger and Merhav~\cite{wm} consider a fixed number of uniform draws with replacement. In our notation, the lower bound on the pooled capacity stated in their preprint (\href{https://arxiv.org/abs/2109.12549v2}{arXiv:2109.12549v2}, Theorem~5, eq.~(12)) is $T_1-mr$ bits per written symbol. For $c_*>c_1$ and $0\le r\le c_1$, the proof of Theorem~\ref{th:gap} gives $\CP(r)\le T_1-mr$ in~\eqref{eq:sandwich}, with strict inequality for $r_{\Pool}<r\le c_1$.

Consider the quaternary erasure channel of Example~\ref{ex:intro} with erasure probability $1/2$, $2M$ uniform draws with replacement, and $r=0.8$. The uniform input attains $c_j=2(1-2^{-j})$ for every $j$, so $T_1-mr=\CG(r)$. The single-read constraint in~\eqref{eq:capB} reduces the rate precisely for the counts $j$ satisfying $c_j-0.8>0.2j$, namely $2\le j\le5$. Under the limiting read-count law $p_j=e^{-2}2^j/j!$, the proposed lower bound exceeds the pooled capacity by
\[
 T_1-mr-\CP(r)
 =\sum_{j=2}^{5}p_j(c_j-0.8-0.2j)
 =\frac{193}{150}e^{-2}\simeq0.17413 .
\]
Table~\ref{tab:coverage} gives $\CP\simeq0.39838$ and $\CG\simeq0.57251$ bits per written base.

\section{Proof of Theorem~\ref{th:cap} and Corollary~\ref{cor:dependent}}\label{sec:proof}

The bound in~\eqref{eq:capB} takes a minimum at each read count. We show that one code for the entire file attains the average of these minima. Conditional on the read counts, we bound the error probability of a random code and the probability of correct decoding for an arbitrary code. Averaging these bounds gives the capacity formulas. Section~\ref{sec:exponents} uses the same conditional bounds to determine the two exponents.

\subsection{Conditional Coding Bounds}

Fix the receiver $\Obs$ and the parameter $r$, and abbreviate $f_j(u)=f_{\Obs,j}(u,r)$. Truncate the read counts at a positive integer $K$. For row $i$ choose a profile $u^{(i)}$ before sampling and put
\begin{align}
 f_j^-(u)&=f_j(u)\ind_{\{j\le K\}},\qquad
 f_j^+(u)=f_j^-(u)+\kappa\ind_{\{j>K\}},\nonumber\\
 Z^\pm&=\frac1M\sum_{i=1}^M f_{N_i}^\pm(u^{(i)}),\qquad S=\sum_{i=1}^M N_i .\label{eq:Z}
\end{align}
Here $S$ is the total number of reads. For strands read more than $K$ times, the achievability argument ignores their contributions, while the converse reveals the entire input strand to the decoder at a cost of $L\kappa$ bits per strand. These choices give $Z^-$ and $Z^+$, respectively. We use $2^{-\omega(M)}$ for a quantity that, for every fixed $a>0$, decays faster than $2^{-aM}$.

\begin{samepage}
\Needspace{4\baselineskip}
\begin{lemma}[Conditional coding bounds]\label{lem:bounds}
Fix $R,\eta>0$, $K$, and $F=\lceil 2^{MLR}\rceil$. The count vector may have any law independent of the file.
\begin{enumerate}[label=(\roman*)]
\item For any assignment of profiles to the rows from a fixed finite subset of $\U$, there exists a code with $F$ messages such that
\begin{equation}\label{eq:direct}
 P_{\rm e}\le\Pr\big(\{Z^-<R+\eta\}\cup\{S>M\sqrt L\}\big)+2^{-\omega(M)}.
\end{equation}
\item For every code with at least $F$ messages, one can assign profiles to the rows of each codeword using only that codeword $\xx(w)$ so that
\begin{equation}\label{eq:conv}
 P_{\rm s}\le \frac{1}{|\mathcal C|}\sum_{w=1}^{|\mathcal C|}\Pr\{Z^+(w)>R-\eta\}+2^{-\Omega(ML)},
\end{equation}
where $|\mathcal C|$ is the number of messages and $Z^+(w)$ uses the profiles for message $w$.
\end{enumerate}
\end{lemma}
\end{samepage}

\subsection{Achievability}\label{sec:direct}

To prove part~(i) of Lemma~\ref{lem:bounds}, we apply a threshold test directly to each possible file~\cite{verdu}. For each candidate codeword, the decoder computes a score for each row by summing over tuples of reads. It then multiplies the row scores and normalizes the product by its expectation under an independently generated codeword. The decoder thus need not determine the origins of the reads in advance.

First suppose that all rows use the same distribution $P$, and generate every codebook symbol independently according to $P$. Write $W_j(y|x)=\prod_{\ell=1}^jW(y_\ell|x)$ and $Q_j=PW_j$. For an input of length $L$, the channel $W_j^{\otimes L}$ generates $j$ reads column by column.

Let $D$ be a multiset of reads selected by the decoder from the channel output. For receiver $\Pool$, let $\mathcal T_j(D)$ consist of all ordered tuples of $j$ distinct occurrences in $D$. We count repeated occurrences of the same read separately. Positions occupied by reads from the same strand form a block. The possible assignments of positions to common sources thus correspond to the partitions of $[j]$, whose set we denote by $\Pi_j$. For receiver $\Grp$, we keep only intact groups. Each group of size $j$ gives one tuple in any fixed internal order, and $\Pi_j=\{\{[j]\}\}$.

For a tuple $y$ and $B\subseteq[j]$, write $y_B$ for the corresponding subtuple. A partition with $|\pi|$ blocks allows at most $M^{|\pi|}$ assignments of source strands. Accordingly, define
\begin{align}
 D_j^*(y)&=\max_{\pi\in\Pi_j}M^{|\pi|}
                 \prod_{B\in\pi}Q_{|B|}^{\otimes L}(y_B),\nonumber\\
 G_x(D)&=1+\sum_{j=1}^K\sum_{y\in\mathcal T_j(D)}
            \frac{W_j^{\otimes L}(y|x)}{D_j^*(y)},\label{eq:score}\\
 w_j(y)&=\frac{Q_j^{\otimes L}(y)}{D_j^*(y)},\qquad
 A(D)=1+\sum_{j=1}^K\sum_{y\in\mathcal T_j(D)}w_j(y).\nonumber
\end{align}
Set a ratio to zero whenever its denominator vanishes. For fixed $D$ and $X'\sim P^{\otimes L}$, we have $\E G_{X'}(D)=A(D)$. Hence, the normalized file score
\begin{equation}\label{eq:normalized}
 \mathcal L(\xx,D)=\frac{\prod_{i=1}^M G_{x_i}(D)}{A(D)^M}
\end{equation}
has the mean $1$ for a codeword drawn independently of the reads. Independence across its rows gives the product of expectations, even when several summands use the same read.

Next, we bound the score of the transmitted file. Suppose that all $j$ reads from the row $i$ are retained in $D$, where $1\le j\le K$. Form a tuple $y$ from these reads. For every $\pi\in\Pi_j$,
\[
 \log\frac{W_j^{\otimes L}(y|x_i)}{\prod_{B\in\pi}Q_{|B|}^{\otimes L}(y_B)}
 =\sum_{B\in\pi}\log\frac{W_{|B|}^{\otimes L}(y_B|x_i)}{Q_{|B|}^{\otimes L}(y_B)} .
\]
Since all these reads come from the same strand, the right-hand side divided by $L$ converges in probability to $\sum_{B\in\pi}u_{|B|}$. The law of large numbers applies because the single-symbol information density is bounded above by $-\log P(X)$ and falls below $-a$ with probability at most $2^{-a}$.

The denominator in~\eqref{eq:score} involves a maximum over partitions. We must therefore find a partition minimizing $\sum_{B\in\pi}u_{|B|}-|\pi|r$. Suppose $j>1$ and put $k=|\pi|$. By discrete concavity, the point $(s,u_s)$ lies on or above the chord joining $(1,u_1)$ and $(j,u_j)$. Taking $s=|B|$ and summing over the blocks gives
\begin{equation}\label{eq:chord}
 \sum_{B\in\pi}u_{|B|}-kr\ \ge\
 \frac{j-k}{j-1}(u_j-r)+\frac{k-1}{j-1}j(u_1-r).
\end{equation}
The right-hand side is a convex combination of $u_j-r$ and $j(u_1-r)$. A single block attains the first endpoint and $j$ singletons attain the second. The minimum over all partitions for receiver $\Pool$ is therefore the smaller endpoint. Receiver $\Grp$ admits only the single block. The constant $1$ in $G_x$ gives a lower bound of zero on its logarithm, so taking the positive part yields $f_j(u)$ in each case. For $j=1$ the two endpoints coincide.

Fix $\epsilon,\delta>0$. Call a row bad if the positive part of the log of its true summand in \eqref{eq:score} is below $L(f_j(u)-\delta)$. Before any rows are discarded, the probability of a bad row is bounded by $\rho_L=o(1)$ uniformly over $1\le j\le K$, since there are finitely many partitions and $r_L\to r$. Conditional on $\NN$, these tests on the transmitted random codeword are independent across rows. The probability of more than $\epsilon M$ bad rows is at most $2^M\rho_L^{\epsilon M}=2^{-\omega(M)}$.

It remains to control $A(D)$ in the denominator. For now, let $D$ contain all reads from rows with $1\le N_i\le K$. Enumerate the tuples by their sources before shuffling. For a tuple whose true partition is $\pi$, averaging over the transmitted codeword and channel gives the law $\prod_{B\in\pi}Q_{|B|}^{\otimes L}$. Lower-bounding $D_j^*$ by the term for this partition yields
\[
 \E[w_j(Y)\mid\NN]\le M^{-|\pi|}\sum_y Q_j^{\otimes L}(y)=M^{-|\pi|}.
\]
There are at most $M^{|\pi|}K^j$ such tuples. For grouped reads $w_j$ is invariant to the internal order. In either case
\begin{equation}\label{eq:first}
 \E[A(D)-1\mid\NN]\le B_K:=\sum_{j=1}^K K^j|\Pi_j|.
\end{equation}

Tuples can share reads, so the expectation bound alone does not give the required decay rate. Put $h=\lfloor\epsilon M/K\rfloor$. Consider the event that, after removing all reads of any set of at most $\epsilon M$ source rows, the remaining multiset $D$ still satisfies $A(D)-1>2^{\delta L}$. Select a tuple, remove all its source rows, and repeat. Each step removes at most $K$ rows. Until we have selected $h$ tuples, the sum of the available tuple weights at each step therefore exceeds $2^{\delta L}$. On this event,
\[
 \sum_{(\tau_1,\ldots,\tau_h)}\prod_{\ell=1}^h w(\tau_\ell)>2^{h\delta L},
\]
where the sum runs over ordered sequences of tuples with pairwise disjoint sets of source rows, and $w(\tau)$ is the weight of tuple $\tau$. Given the counts, the factors in each product are independent. Factoring each expectation and then dropping the disjointness restriction bounds the expectation of the sum by $B_K^h$, by~\eqref{eq:first}. Markov's inequality bounds the probability of the event by $(B_K2^{-\delta L})^h=2^{-\Omega(ML)}$.

Combining the numerator and denominator bounds shows that, except on an event of probability $2^{-\omega(M)}$, there exists a choice of $D$ for which $\log A(D)\le1+\delta L$ and
\begin{equation}\label{eq:truescore}
 \frac{\log\mathcal L(\xx,D)}{ML}
 \ge Z^- - 2\epsilon\kappa-2\delta-\frac1L .
\end{equation}
The two losses of $\epsilon\kappa$ account for deleted rows and failed tests.

So far we have used the true read origins to select $D$. We will remove the decoder's dependence on these origins by averaging over the possible selections. First extend the argument to rows using $a$ prescribed input distributions. Partition the rows according to their distributions and apply the argument within each class, retaining $M$ in~\eqref{eq:score}. In each class allow at most $\epsilon M/a$ additional deletions and as many failed row tests. A class smaller than this limit can be discarded in its entirety. Normalize each class score by the corresponding $A(D)$ raised to the number of rows in that class. The product of the class scores still satisfies~\eqref{eq:truescore}.

The proof of~\eqref{eq:truescore} uses the true origins of the reads to select $D$. The decoder averages the product of class scores uniformly over all assignments. For $\Pool$, an assignment places each read in one of the $a$ classes or discards it. For $\Grp$, it assigns or discards whole groups. The assignment used in the proof has weight at least $(a+1)^{-S}$. On $S\le M\sqrt L$, the loss in normalized log score is therefore at most $\log(a+1)/\sqrt L$. Given the output, the averaged score of each incorrect file still has mean $1$.

Declare the unique file whose averaged score exceeds $2^{ML(R+\eta/2)}$, and declare an error otherwise. Choose $\epsilon,\delta$ with $2\epsilon\kappa+2\delta<\eta/2$. On $Z^-\ge R+\eta$ and $S\le M\sqrt L$, \eqref{eq:truescore} implies that the true file passes except with probability $2^{-\omega(M)}$ for all large $L$. Markov's inequality and a union bound over the $F-1$ competitors give at most $2^{-ML\eta/2}$ for a false crossing. Averaging over counts and the codebook proves \eqref{eq:direct}.

\subsection{A Likelihood Ratio Bound for Shuffled Outputs}\label{sec:bag}

The converse applies to arbitrary codewords, including those with repeated rows. We first consider arrays whose rows have a common type, the empirical distribution of the symbols in a row. Using the distribution approximation arguments in~\cite{liu,han}, we construct a single reference law for all arrays of that type.

\begin{samepage}
\Needspace{4\baselineskip}
\begin{lemma}[Likelihood ratio for rows of a common type]\label{lem:bag}
Let $n\ge1$ rows $x_i\in\X^L$ have the same type $P$. Draw $Y_i$ independently with laws $V_i=V^{\otimes L}(\cdot|x_i)$ and apply a uniform random permutation to the outputs. Denote the law of the ordered result by $S_{\xx}$. Set $Q=(PV)^{\otimes L}$ and $\imath_i=\log(V_i(Y_i)/Q(Y_i))$. There is a permutation-invariant reference $R_*$ depending only on $n,P,V,L$ such that, for any $t>0$, with probability at least $1-2^{-t}$,
\begin{equation}\label{eq:bag}
 \log\frac{S_{\xx}}{R_*}\le \sum_{i=1}^n[\imath_i-\log n]_+ + n b_L+t .
\end{equation}
Here $b_L=\log e+\kappa+1+\log(L+1)$. For several independent collections of outputs, the bounds can be summed with a single additive term $t$ and the same exceptional probability.
\end{lemma}
\end{samepage}
\begin{proof}
The output law of a uniformly selected row is $\mu=n^{-1}\sum_iV_i$. Enlarging the sum over permutations to a sum over all maps $[n]\to[n]$ gives the pointwise bound $S_{\xx}\le(n^n/n!)\mu^{\otimes n}$. Since $\mu$ still depends on the input array, we approximate it using a short list and then average over all lists. Let $k=\lfloor n/(L+1)\rfloor$ and $h=k+1$. For $v\in(\X^L)^k$, define
\[
 \nu_v=\frac{hQ+\sum_{\ell=1}^k V^{\otimes L}(\cdot|v_\ell)}{2k+1},
 \qquad R_* = q^{-kL}\sum_v \nu_v^{\otimes n}.
\]
Each product in the mixture has weight $q^{-kL}$. Since $kL\le n$ and $n^n/n!\le e^n$, for every $v$,
\begin{equation}\label{eq:mix}
 \log\frac{S_{\xx}}{R_*}\le n(\log e+\kappa)
               +\sum_{i=1}^n\log\frac{\mu(Y_i)}{\nu_v(Y_i)} .
\end{equation}
By permutation invariance we may evaluate the right-hand side on the original independent outputs. To choose a list for the given array, draw $J_0,\ldots,J_k$ independently and uniformly from $[n]$ and set $v_\ell=x_{J_\ell}$ for $1\le\ell\le k$. We first show that
\begin{equation}\label{eq:ratio}
 \E_v\,\frac1n\sum_i \E_{Y_i}
 \left[\frac{\mu(Y_i)}{\nu_v(Y_i)}\,2^{-[\imath_i-\log h]_+}\right]\le2 .
\end{equation}
Whenever $\mu(y)>0$, the common type guarantees $Q(y)>0$. Write $a_\ell=V_{J_\ell}(y)/Q(y)$ and $s=\sum_{\ell=1}^k a_\ell$. With $J_0$ denoting the row index being averaged over, the clipping factor replaces $a_0$ by $\min\{a_0,h\}$. Since $2k+1\le2h$, the left-hand side of~\eqref{eq:ratio} is at most
\[
 2\sum_y\mu(y)\E\frac{h\min\{a_0,h\}}{h+s}
 \ \le\ 2\sum_y\mu(y)\E\frac{h a_0}{a_0+s}
 \ \le\ 2.
\]
The first inequality follows by considering $a_0\le h$ and $a_0>h$ separately. The second uses exchangeability of $a_0,\ldots,a_k$ and the identity $h=k+1$, with the convention $0/0=0$.

By averaging, fix a list for which the inner average in \eqref{eq:ratio} is at most two. The choice is made before drawing the outputs. Independence and the arithmetic--geometric mean inequality bound the expectation of the product of the $n$ bracketed factors by $2^n$. Thus the product exceeds $2^{n+t}$ with probability at most $2^{-t}$. Insert this bound into \eqref{eq:mix} and use
\[
 [\imath_i-\log h]_+\le [\imath_i-\log n]_+ +\log(L+1),
\]
which follows from $n/h\le L+1$. This proves \eqref{eq:bag}. For several independent collections multiply all factors before applying Markov's inequality. The reference includes every possible list and is common to all arrays of the specified type.
\end{proof}

To replace the information densities in~\eqref{eq:bag} by mutual informations, we need a concentration bound uniform over all types. The mean of $\imath_i$ is $LI(P,V)$. Conditional on an input symbol $x$, each summand $z$ is at most $\log(1/P(x))$ and satisfies $\Pr(z<-a\mid x)\le2^{-a}$. Replacing $z$ by $\max\{z,-a\}$ raises its mean by at most $2^{-a}/\ln2$. Since $\sum_xP(x)(a+\log(1/P(x)))^2$ is uniformly bounded over all types, Hoeffding's lemma~\cite{hoeffding} gives, for $s>0$,
\[
 \E 2^{s[\imath_i-LI(P,V)]_+}
 \le 1+2^{sL2^{-a}/\ln2+C'_{q,a}s^2L}.
\]
Here $C'_{q,a}$ is independent of $V,P,L$. For at most $KM$ independent row outputs, multiply these estimates and use Markov's inequality. Given $\delta>0$, choose $a$ large and then $s$ small so that $K(2^{-a}/\ln2+C'_{q,a}s)<\delta/2$. The sum of the positive deviations exceeds $\delta ML$ with probability $2^{-\Omega(ML)}$, uniformly over all rows and collections.

\subsection{Converse for Arbitrary File Codes}\label{sec:enhance}

We prove Lemma~\ref{lem:bounds}(ii). Give the decoder the count vector, each row's type, and the input rows with $N_i>K$. The decoder can simulate the outputs of those rows. Partition the rows with $1\le N_i\le K$ into classes of common type $P$ and count $j$. In a class of size $n$, consider two enhancements of the observation.
\begin{enumerate}[label=(\alph*)]
\item Combine the $j$ reads of each strand into a tuple and uniformly permute the $n$ tuples. Either channel output can be simulated from the result.
\item Collect one read from each strand in each of $j$ rounds, applying independent random permutations within the rounds. Pooling the rounds gives the pooled output.
\end{enumerate}

Write $A_s=[LI_s(P)-\log n]_+$. For~(a), apply Lemma~\ref{lem:bag} with $V=W_j$. For~(b), the round outputs are independent given the file and the read counts, so we can apply the lemma with $V=W$ to all $j$ rounds at once. The concentration bound of the preceding subsection and $[a+b]_+\le[a]_++[b]_+$ give the respective leading terms $nA_j$ and $njA_1$ for this class. Use~(a) for $\Grp$. For $\Pool$, choose the smaller bound separately for each class. This choice depends only on the class information already revealed.

There are at most $T_L=(L+1)^q$ row types. Replacing $\log n$ by $\log M$ in all classes incurs a total cost at most
\[
 K\sum_{\mathcal J}n_{\mathcal J}\log(M/n_{\mathcal J})
 \le KM\log(KT_L+1).
\]
Here $n_{\mathcal J}$ is the number of rows in class $\mathcal J$. Combine the remaining rows into one further class. Dividing the class sizes by $M$ gives a probability vector of length at most $KT_L+1$, and the upper bound on its entropy gives the stated inequality.

To construct a reference law $Q_*$ common to all codewords, draw the read counts according to their true law and choose each row type uniformly. For rows read more than $K$ times, draw the input independently and uniformly from $\X^L$. For the other classes use the product of the reference laws above. Describing the row types costs at most $M\log T_L$ bits. The $L\kappa$ bits required for each row read more than $K$ times are already included in $MLZ^+(w)$. Let $P_i$ denote the type of row $i$ in $\xx(w)$ and take $u^{(i)}(w)=u(P_i)$. Apart from $MLZ^+(w)$, the total deterministic overhead is at most
\[
 M\log T_L+KM\log(KT_L+1)+KM b_L+KML|r_L-r|=o(ML).
\]
Take $t=\eta ML/8$ in Lemma~\ref{lem:bag} and $\delta=\eta/8$ in the concentration bound. Under the enhanced output law $P_w$ for file $w$, uniformly in $w$,
\begin{equation}\label{eq:enhanced}
 \Pr_{P_w}\{\log(P_w/Q_*)>ML(Z^+(w)+\eta/2)\}\le2^{-\Omega(ML)}.
\end{equation}
For a code with $F'$ messages the auxiliary-output testing bound~\cite{poly} gives, for every $\gamma>0$,
\begin{equation}\label{eq:test}
 P_{\rm s}\le \frac1{F'}\sum_{w=1}^{F'}
 \Pr_{P_w}\left\{\log\frac{P_w}{Q_*}>\log F'-\gamma\right\}+2^{-\gamma}.
\end{equation}
Indeed, on the complement of each event, $P_w\le F'2^{-\gamma}Q_*$. Multiply by the conditional probability that the decoder outputs $w$ and sum over $w$. This argument also covers randomized decoders that simulate the original channel output. Taking $\gamma=\eta ML/2$ and using $\log F'\ge MLR$ with~\eqref{eq:enhanced} gives~\eqref{eq:conv}, completing the proof of Lemma~\ref{lem:bounds}.

\subsection{Averaging Over the Read Counts}\label{sec:average}
\begin{proof}[Proof of Theorem~\ref{th:cap}]
Denote the maximum in the corresponding capacity formula by $C$. A maximizing input exists by compactness of $\U$ and uniform convergence of the truncated sums. For any $0<R<C$, use the same maximizing input in all rows and choose $\eta>0$ and $K$ so that $\E Z^->R+\eta$. Applying the law of large numbers to $Z^-$ and $S/M$ in~\eqref{eq:direct} shows that the error probability vanishes.

Conversely, independence of encoding and sampling gives $\E Z^+(w)\le C+\kappa\Pr(N>K)$ for every file. If the lower limit of the rate exceeds $C$, choose $R$ strictly between them. Then choose $\eta>0$ and $K$ so that this expectation is less than $R-2\eta$. Applying Hoeffding's inequality to the $M$ independent bounded terms in $Z^+(w)$ and using~\eqref{eq:conv} gives $P_{\rm s}\le 2^{-\Omega(M)}$.

Finally, the counts from $n=\lfloor\lambda M\rfloor$ uniform draws with replacement have the law of independent $\Pois(\lambda)$ counts conditioned on $S=n$. Stirling's formula gives $\Pr(S=n)=\Theta(M^{-1/2})$. Before conditioning, the probability that $Z^\pm$ deviate from their means by any fixed positive amount decays exponentially. Dividing by $\Pr(S=n)$ preserves exponential decay. Since $S=n$ implies $S\le M\sqrt L$ for all sufficiently large $L$, the same conclusions follow.
\end{proof}

\begin{proof}[Proof of Corollary~\ref{cor:dependent}]
Conditional on the histogram of read counts, exchangeability makes the counts at any two distinct positions equivalent to two draws without replacement from this histogram. Their joint law is within $1/M$ in total variation of two independent draws from the histogram. Thus the conditional variances of $Z^\pm$ are uniformly $O(\kappa^2/M)$. The conditional means involve only the first $K+1$ frequencies and the remaining tail mass. Replacing the law of large numbers in the proof of Theorem~\ref{th:cap} by convergence in probability of these frequencies gives the capacity formulas and the strong converse. If a common maximizing input exists, using it in every row maximizes $Z^-$ term by term. Each term of $Z^+$ is also bounded by its value at this input. The bounds then depend only on the histogram, so exchangeability is unnecessary.
\end{proof}

\section{Read Allocation and Mean Coverage}\label{sec:depth}

\subsection{Poisson Sampling}

In Theorem~\ref{th:gap}, we fixed the read-count distribution and varied $r$. We now fix $r$ and first study how mean coverage affects the gain under Poisson sampling. We then optimize the read-count distribution at a prescribed mean. For $N\sim\Pois(\lambda)$, denote the gain by $\Delta_\lambda(r)$. Suppose there is a common maximizing input and $r<c_1$. Write $g_j$ for the difference between the two contributions at read count $j$. Then $g_0=g_1=0$ and
\begin{align}
 g_j&=[c_j-c_1-(j-1)(c_1-r)]_+,\quad j\ge2,\nonumber\\
 \Delta_\lambda(r)&=e^{-\lambda}\sum_{j\ge2}g_j\frac{\lambda^j}{j!}.\label{eq:gcoeff}
\end{align}

\begin{samepage}
\Needspace{4\baselineskip}
\begin{proposition}[Grouping gain as a function of mean coverage]\label{prop:depth}
Suppose a common maximizing input exists and $2c_1-c_2<r<c_1$. Then $\Delta_\lambda(r)$, as a function of $\lambda$, has a unique maximizer in $(0,\infty)$ and tends to zero both as $\lambda\downarrow0$ and as $\lambda\to\infty$. On the other hand, if $c_j>c_1$ for some $j$, the gain $\max_r\Delta_\lambda(r)$ optimized over $r$ is strictly increasing in $\lambda$.
\end{proposition}
\end{samepage}
\begin{proof}
Since $c_j\le\kappa$ and $r<c_1$, we have $g_j=0$ whenever $(j-1)(c_1-r)\ge\kappa-c_1$. The expression inside the positive part in~\eqref{eq:gcoeff} is discretely concave for $j\ge1$, equals zero at $j=1$, and is positive at $j=2$. Ignoring zeros, the differences $g_{j+1}-g_j$ change sign once, from positive to negative. Dividing by $j!$ gives the coefficients of the polynomial $e^\lambda\partial_\lambda\Delta_\lambda(r)$. Descartes' rule of signs gives at most one positive root. The polynomial is positive near zero and negative for large positive arguments, so the root exists and gives the unique maximum. Both endpoint limits follow from~\eqref{eq:gcoeff}.

For the second assertion, Theorem~\ref{th:gap} reduces the comparison to the gains at $r=c_1$. Take a profile attaining~\eqref{eq:peak} at the smaller mean. The sequence $[u_j-c_1]_+$ is nondecreasing and nonconstant. Adding an independent Poisson count of positive mean therefore strictly increases its expectation. Maximizing at the larger mean proves the assertion.
\end{proof}

\begin{figure}[!htbp]
\centering
\includegraphics[width=\linewidth]{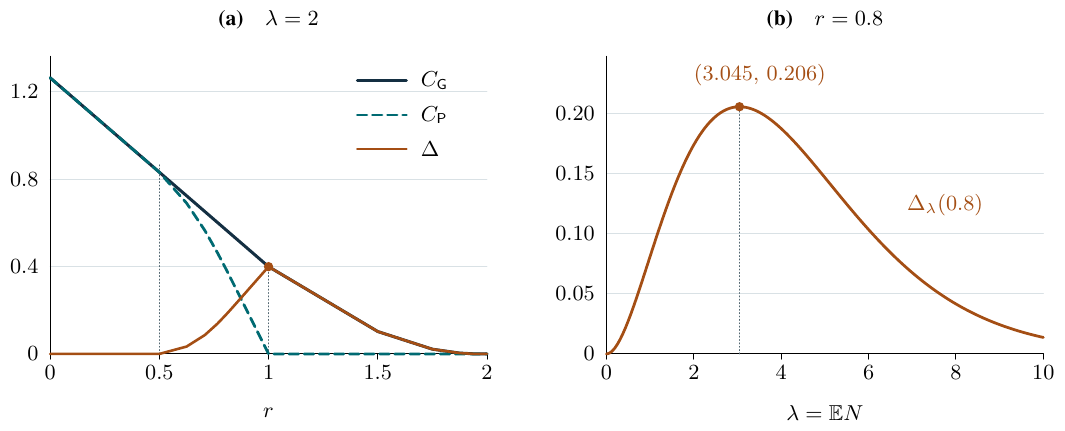}
\caption{Capacities and grouping gain under Poisson sampling for a quaternary erasure channel with erasure probability $1/2$. Rates are in bits per written base. (a) For $\lambda=2$, $\CG$ and $\CP$ coincide for $r\le0.5$, and $\CG$ and $\Delta$ coincide for $r\ge1$. (b) At $r=0.8$, the gain first increases and then decreases with mean coverage.}\label{fig:rates}
\end{figure}

Figure~\ref{fig:rates} illustrates the two optimizations for a quaternary erasure channel with erasure probability $1/2$. Here $c_j=2(1-2^{-j})$. At $\lambda=2$ the gain peaks at $r=1$, with value $(1-e^{-1})^2$. At $r=0.8$ the only nonzero coefficients in \eqref{eq:gcoeff} are $(g_2,g_3,g_4,g_5)=(0.30,0.35,0.275,0.1375)$. The maximizing mean is $3.04489$ to five decimal places, giving $0.20575$ bits per written base.

\subsection{Optimal Allocation at a Fixed Mean Read Count}

Among all i.i.d. read-count laws with $\E N=\lambda$, we seek those that maximize each capacity. Fix a profile $u$ and write $a_j=f_{\Grp,j}(u,r)$ and $b_j=f_{\Pool,j}(u,r)$. Put $l=\lfloor\lambda\rfloor$ and $\theta=\lambda-l$.

\begin{samepage}
\Needspace{4\baselineskip}
\begin{proposition}[Optimal read-count distributions]\label{prop:alloc}
Let $N$ take the values $l,l+1$ with probabilities $1-\theta,\theta$, respectively. This law maximizes $\CP$. For grouped reads, first fix the profile $u$. If $a_j>0$ for some read count, let $k$ be the smallest integer attaining the maximum of $a_j/j$ over~$j\ge1$.~Then
\begin{equation}\label{eq:allocate}
 \max_{p:\,\E N=\lambda}\sum_j p_j a_j=
 \begin{cases}
 \lambda a_k/k,&0\le\lambda\le k,\\
 (1-\theta)a_l+\theta a_{l+1},&\lambda\ge k .
 \end{cases}
\end{equation}
The two lines are attained by a law on $\{0,k\}$ and by the adjacent-integer law, respectively. When one profile attains all $c_j$, these choices for that profile maximize both capacities simultaneously.
\end{proposition}
\end{samepage}
\begin{proof}
If $u_1\le r$ all $b_j$ vanish. Otherwise $b_j$ is the minimum of two concave sequences on the positive integers. The inequality $b_2\le2b_1$ extends concavity to the origin. Jensen's inequality applied to the linear interpolation proves optimality of the adjacent-integer law for every profile, hence for $\CP$.

For the grouped objective, $a_j/j\to0$, so $k$ exists. The line from the origin to $(k,a_k)$ majorizes all earlier points. Maximality of $a_k/k$ gives $a_{k+1}-a_k\le a_k/k$, and the subsequent increments are nonincreasing because $a_j=u_j-r$ for $j\ge k$. The line followed by the interpolated tail is a concave majorant. Mixing the counts at the endpoints of the relevant segment attains it. To optimize $\CG$, maximize \eqref{eq:allocate} over $u$, taking value zero when all $a_j$ vanish. A maximizer exists since truncating the expectation at $K$ has error at most $\kappa\lambda/(K+1)$ uniformly over the admissible laws.

With a common optimizer $a_k/k\ge a_1$ implies $b_k=ka_1$. For $\lambda\le k$, mass $\lambda/k$ at $k$ and the rest at zero attain the pooled upper bound $\lambda a_1$. For $\lambda\ge k$ the adjacent-integer law attains both~maxima.
\end{proof}

\section{Read Channels With Synchronization Errors}\label{sec:sync}

For a memoryless read channel, symbols at the same position in different reads of a strand correspond to the same input symbol. Insertions and deletions disrupt this alignment~\cite{hedges}. Yan, Liang, and Wu~\cite[Sec.~II]{yan} studied a storage model with at most one output per strand after consensus. We retain every read and model synchronization errors within a read by a random-string channel~\cite{dob}. For a single read per strand over a binary deletion channel, Mergen~\cite{mergen} obtained the capacity and an exponential strong converse.

Each input symbol $x$ independently produces a finite string with law $R_x$ over a finite output alphabet. Its expected length is at most $\mu<\infty$. Concatenating these strings in order gives one read. The decoder sees the boundaries between reads but not between the constituent strings. An empty read therefore still counts as one read. Conditional on the input and the read counts, the reads are independent.

\subsection{Block Approximation}

Partition the input into blocks of $b$ symbols. If the decoder knew the output boundaries of each block, it could treat the input blocks as single symbols and reduce the problem to the memoryless case. Let $X^b\sim P_b$, and let $Y_1^{(b)},\ldots,Y_j^{(b)}$ be the concatenated outputs of $j$ independent reads of that same block. Define
\begin{equation}\label{eq:blockprofile}
 v_{0,b}=0,\qquad
 v_{j,b}(P_b)=\frac1b I(X^b;Y_1^{(b)},\ldots,Y_j^{(b)}).
\end{equation}
Write $v_b(P_b)=(v_{j,b}(P_b))_{j\ge0}$. The distribution $P_b$ may vary with the block length but must be the same for all $j$. We now use $\U$ for the set of all coordinatewise subsequential limits as~$b\to\infty$,~namely,
\[
 \U=\bigcap_{B\ge1}\overline{\bigcup_{b\ge B}
 \{v_b(P_b):P_b\in\mathcal P(\X^b)\}} .
\]
The closures are taken in the compact product $[0,\kappa]^{\mathbb N_0}$. Thus $\U$ is nonempty and compact. To bound the information lost by hiding the block boundaries, define
\begin{align*}
 F_{\Obs,b}(r)&=\max_{P_b}\sum_j p_j f_{\Obs,j}(v_b(P_b),r),\\
 \hg(z)&=(1+z)\log(1+z)-z\log z ,
\end{align*}
with $0\log0=0$. Among nonnegative integer-valued random variables of mean at most $z$, the maximum entropy is $\hg(z)$, attained by a geometric distribution.

\begin{samepage}
\Needspace{4\baselineskip}
\begin{theorem}[Capacity with hidden symbol boundaries]\label{th:sync}
For the random-string channel, the conditional bounds in Lemma~\ref{lem:bounds}, the strong converse and sampling rules in Theorem~\ref{th:cap}, and the gain characterization in Theorem~\ref{th:gap} hold with the limiting set $\U$. The capacities satisfy
\begin{gather}
 \CD(r)=\max_{u\in\U}\sum_jp_jf_{\Obs,j}(u,r)
 =\lim_{b\to\infty}F_{\Obs,b}(r)=\inf_{b\ge1}F_{\Obs,b}(r),\label{eq:syncformula}\\
 0\le F_{\Obs,b}(r)-\CD(r)
 \le \sum_{j\ge1}p_j\min\{\kappa,j\hg(b\mu)/b\}
 \le \bar n\,\hg(b\mu)/b.\label{eq:sync}
\end{gather}
The same bound applies to $|(F_{\Grp,b}-F_{\Pool,b})-\Delta|$.
\end{theorem}
\end{samepage}

\subsection{Proof of Theorem~\ref{th:sync}}

We compare finite-block mutual informations with their limiting profiles using a common input law for all read counts. For every $b$ and $u\in\U$, there is a single distribution $P_b$ such that
\begin{equation}\label{eq:dominate}
 v_{j,b}(P_b)\ge u_j\qquad (j\ge1) .
\end{equation}
To see this, split a length-$l$ input from a sequence defining $u$ into $a=\lfloor l/b\rfloor$ blocks and a suffix. Reveal the output lengths of the blocks in each read. Conditional independence across blocks and subadditivity of entropy give
\[
 l v_{j,l}(P_l)\le b\sum_{i=1}^a v_{j,b}(P_{b,i})+b\kappa
 \le ab\,v_{j,b}(\overline P_b)+b\kappa ,
\]
where $P_{b,i}$ are the block marginals and $\overline P_b$ is their average. The second inequality is concavity. A convergent subsequence of these averages is independent of $j$, which proves \eqref{eq:dominate}.

Conversely, repeat a fixed $P_b$ independently on consecutive blocks. With the cuts revealed, their mutual informations add. Each hidden length has entropy at most $\hg(b\mu)$, by the relative entropy bound against the geometric law. Taking a joint subsequential limit for all counts yields~$u\in\U$~with
\begin{equation}\label{eq:compare}
 v_{j,b}(P_b)-j\hg(b\mu)/b\le u_j\le v_{j,b}(P_b)\qquad(j\ge1).
\end{equation}
These comparisons also give the concavity needed in Theorem~\ref{th:gap}. For two limiting profiles, choose block distributions as in~\eqref{eq:dominate} and mix them with weights $\alpha,1-\alpha$. By concavity of mutual information and~\eqref{eq:compare}, coordinate $j$ of the resulting limiting profile falls short of the corresponding convex combination by at most $j\hg(b\mu)/b$. Letting $b\to\infty$ and using compactness gives a profile in $\U$ that dominates this convex combination coordinatewise. The pooled objective with the positive parts removed is coordinatewise nondecreasing in the profile and jointly concave in $(u,r)$. Its maximum is therefore concave on $[0,c_1]$. Discrete concavity in $j$ follows by passing to the limit in~\eqref{eq:concavity}.

\emph{Converse.} Fix $K$ and then $b$. Write $L=ab+s$ with $0\le s<b$. Reveal the output boundaries of the complete blocks and the suffix. The complete blocks form a memoryless channel with finite input alphabet $\X^b$, a countable output alphabet, and $(\log M)/a\to br$. Apply Section~\ref{sec:enhance} to this channel, further subdividing each class according to its input suffix. This costs at most $b\kappa$ additional bits per row. Since every row in a class has the same suffix, the decoder can simulate and append its output even when the rounds are shuffled independently.

Let $P_b$ be the empirical distribution of the complete input blocks in a row. For $j\le K$, normalizing by $L$ gives a contribution of $f_{\Obs,j}(v_b(P_b),r)+o(1)$ per written symbol. By~\eqref{eq:compare}, we can choose a profile $u$ independently of the read count so that this contribution is at most
\[
 f_{\Obs,j}(u,r)+K\hg(b\mu)/b+o(1).
\]
Indeed, the errors in both terms of~\eqref{eq:branches} are at most $j\hg(b\mu)/b$, including the factor $j$ multiplying the single-read term. Choose $b$ large enough to absorb the approximation error in the slack in~\eqref{eq:conv}. With $b$ fixed as we take the storage limit, the remainder $2^{-\Omega(Ma)}$ is still $2^{-\Omega(ML)}$.

\emph{Achievability.} Since the decoder does not see the true cuts, we must bound the cost of enumerating them. For each target profile choose a block distribution as in~\eqref{eq:dominate}, draw complete blocks independently, and append a fixed suffix. For the analysis, first apply the file test to the complete blocks using the true cuts.

Set $T=\lfloor(\mu+1)L\rfloor$. For rows with $1\le N_i\le K$, discard all reads of a row if any read is longer than $T$. The probability of this event is $o(1)$ uniformly over the inputs. To see this, truncate the output length of each symbol at a fixed level. The bounded part concentrates by Chebyshev's inequality. Since the input alphabet is finite and all the mean output lengths are finite, the tail expectations can be made uniformly small. Apply Markov's inequality to the tails and then let the truncation level grow. Thus the probability of discarding more than $\epsilon M$ additional rows is $2^{-\omega(M)}$. All tuple weights are nonnegative, so discarding reads cannot increase the normalization factor.

The decoder still averages over the assignments in Section~\ref{sec:direct}. It sets the score to zero if more than $KM$ reads are retained or any retained read exceeds length $T$. Otherwise, split each retained read into $a+1$ segments for the $a$ complete blocks and the suffix, allowing empty segments. When $s=0$, the suffix must be empty. Score only the complete blocks and average the normalized scores over all cuts. This average includes the true cuts, and for each incorrect file the conditional expected score for each choice of cuts is at most $1$. Put $h=\lceil L/b\rceil$. Counting weak compositions gives at most $\binom{T+a}{a}\le\binom{T+h}{h}$ choices per read, so the additional cost per written symbol is at most
\[
 \frac{K}{L}\log\binom{T+h}{h}\le K\hg(b(\mu+1))/b+o(1).
\]
First choose $\epsilon$ small and $b$ large so the discarded rows and cuts consume less than the available rate margin, and then take the storage limit. This proves \eqref{eq:direct}.

\emph{Capacity and error bound.} Section~\ref{sec:average} now gives the first equality of \eqref{eq:syncformula}. Equation \eqref{eq:dominate} gives $\CD\le F_{\Obs,b}$ for every $b$. Applying \eqref{eq:compare} to a block optimizer bounds each contribution loss by $\min\{\kappa,j\hg(b\mu)/b\}$, which proves \eqref{eq:sync} and the two remaining equalities in \eqref{eq:syncformula}. The two approximation errors lie in the same interval starting at zero. Their difference thus satisfies the same absolute bound. \qed

Truncating the block objectives at count $K$ adds at most $\kappa\Pr(N>K)$ to the gain bound. Appendix~\ref{app:ids} derives tighter enclosures for a specific channel by bounding the information carried by the insertion and deletion indicators.

\section{Repeated Reads and the High-Coverage Limit}\label{sec:many}

Increasing the number of reads of a single strand and increasing the mean coverage of the entire pool lead to two distinct limits. The first concerns the repeated-read capacity $c_j$ as $j\to\infty$. For read-count distributions with unbounded support, this limit determines the range of positive grouped capacity. The second must also account for fluctuations in the read counts across strands and the single-read constraint in the pooled capacity formula.

\subsection{Repeated Reads of a Single Strand}\label{sec:mixed}

Consider a quaternary channel with deletions, substitutions, and insertions. Each symbol is deleted with probability $d$. If it survives, it is replaced with probability $s$ by a symbol chosen uniformly from the other three. Independently of deletion, the channel appends a uniformly chosen symbol with probability $t$. Assume
\[
 0\le d<1,\quad 0\le s,t\le1,\quad s\ne3/4,\qquad \mu=1-d+t .
\]
At $d=1$ or $s=3/4$ the output law is input independent. By \eqref{eq:syncformula} and Proposition~\ref{prop:pool} below with $M=1$, $c_j=\lim_{b\to\infty}\max_{P_b}v_{j,b}(P_b)$ is the capacity with $j$ reads of one long strand.

\begin{samepage}
\Needspace{4\baselineskip}
\begin{theorem}[Repeated-read capacity of the quaternary channel]\label{th:many}
For this channel,
\begin{equation}\label{eq:many}
 c_1>0,\qquad 0\le 2-c_j=O\big((\ln j)^{-2}\big).
\end{equation}
For any independent and identically distributed counts of finite mean and unbounded support,
\begin{equation}\label{eq:idspos}
 \CG>0\Longleftrightarrow r<2,\quad
 \CP>0\Longleftrightarrow r<c_1 .
\end{equation}
When $d>0$ and $t<1$, $c_{k+1}>c_k$ for every $k\ge1$. Under these additional conditions, every count law with $m_2>0$ admits an open interval on which $0<\CP<\CG$.
\end{theorem}
\end{samepage}

To analyze both limits, we need lower bounds on single-read and repeated-read mutual information under the same input distribution. The proof combines the marker construction from the coded trace reconstruction~\cite{coded,bls} with the generating function of the mean trace~\cite{nazarov,syncmean}. Cutting a read inside two consecutive markers leaves random strings at both ends of the intervening data segment. Appendix~\ref{app:markers} bounds their effect and proves the following lemma.

\begin{samepage}
\Needspace{4\baselineskip}
\begin{lemma}[An input distribution preserving both single-read and repeated-read information]\label{lem:preserve}
Fix $a\ge1$ and a law $P_a$ on $\X^a$. For all sufficiently large $j$ there is a profile $u^{(j)}\in\U$ such that
\begin{align}
 u^{(j)}_j&\ge H(P_a)/a-O((\ln j)^{-2}),\label{eq:manydata}\\
 u^{(j)}_1&\ge v_{1,a}(P_a)-\hg(a\mu)/a-o(1).\label{eq:onedata}
\end{align}
The constants may depend on the channel, $a$, and $P_a$.
\end{lemma}
\end{samepage}

\begin{proof}[Proof of Theorem~\ref{th:many}]
Choose $a=1$ and the uniform distribution in Lemma~\ref{lem:preserve}. Then $2-c_j=O((\ln j)^{-2})$, and $c_1>0$ follows from $c_j\le jc_1$. Unbounded count support gives $c_*=2$, so Theorem~\ref{th:gap} yields \eqref{eq:idspos}.

Appendix~\ref{app:strict} proves $c_{k+1}>c_k$ for any random-string channel with $c_1>0$ and $\min_x R_x(\varnothing)>0$. Here the empty-emission probability is $d(1-t)$. In this case $m_2>0$ implies $\Delta(c_1)\ge m_2(c_2-c_1)>0$ by \eqref{eq:bound}. Continuity gives a positive gap immediately to the left of $c_1$, where $\CP$ is positive.
\end{proof}

\subsection{Capacity as Mean Coverage Tends to Infinity}\label{sec:deep}

Under independent Poisson sampling, we first take the storage limit in~\eqref{eq:scaling} at fixed mean coverage $\lambda$ and then let $\lambda\to\infty$. The read count of each strand tends to infinity in probability. For any read count $j\ge1$, the pooled contribution in~\eqref{eq:branches} is positive exactly when $u_1>r$. This constraint determines which inputs can contribute a positive rate at high coverage.

First consider a memoryless channel with finite alphabets. Merge input symbols with the same conditional output distribution into $d_0$ equivalence classes. For $r<c_1$, define $h(r)=\max_{P:I_1(P)\ge r}H(P)$ on the reduced input alphabet. Then
\begin{align}
 \lim_{\lambda\to\infty}\CG(r)&=[\log d_0-r]_+,\nonumber\\
 \lim_{\lambda\to\infty}\CP(r)&=
 \begin{cases}h(r)-r,&r<c_1,\\0,&r\ge c_1.\end{cases}\label{eq:dmcdeep}
\end{align}
Indeed, the empirical frequencies of the repeated outputs distinguish the finitely many classes with uniformly vanishing error. By Fano's inequality, $I_j(P)$ converges to $H(P)$ uniformly over input laws on the reduced alphabet. For any such law satisfying $I_1(P)>r$, the quantity $j(I_1(P)-r)$ eventually exceeds $\kappa$, so the pooled contribution converges to $H(P)-r$. Every positive pooled contribution is bounded by $h(r)-r$. Mixing a boundary maximizer with a single-read maximizer approximates it by distributions satisfying $I_1(P)>r$. Since $N$ tends to infinity in probability, these facts give~\eqref{eq:dmcdeep}.

For the quaternary channel of Theorem~\ref{th:many}, we replace the constrained single-symbol entropy by a block entropy. Let $i_{\rm unif}$ denote the single-read information rate for i.i.d. uniform inputs.~Define
\begin{align}
 h_*(r)&=\inf_{a\ge1}\ \max_{P_a:v_{1,a}(P_a)\ge r}
              \frac{H(P_a)}a\quad(r<c_1),\nonumber\\
 i_{\rm unif}&=\inf_{a\ge1}v_{1,a}\big(\mathrm{Unif}(\X^a)\big).
 \label{eq:deepdef}
\end{align}
\begin{samepage}
\Needspace{4\baselineskip}
\begin{proposition}[Capacity at high mean coverage]\label{prop:deep}
For the quaternary channel above, taking the storage limit first and then letting $\lambda\to\infty$ gives
\begin{align}
 \lim_{\lambda\to\infty}\CG(r)&=[2-r]_+,\nonumber\\
 \lim_{\lambda\to\infty}\CP(r)&=
 \begin{cases}h_*(r)-r,&r<c_1,\\0,&r\ge c_1.\end{cases}\label{eq:large}
\end{align}
For $r<c_1$ the limiting gain is positive if and only if $r>i_{\rm unif}$. Moreover,
\[
 \lim_{\lambda\to\infty}\max_r\Delta_\lambda(r)=2-c_1.
\]
\end{proposition}
\end{samepage}
\begin{proof}
For the grouped lower bound, fix $k$ in~\eqref{eq:bound} and let $\lambda\to\infty$ so that $m_k\to1$. Then let $k\to\infty$ so that $c_k\to2$. The upper bound follows from $u_j\le2$.

For the pooled channel, first suppose $r<c_1$. A positive rate requires $u_1>r$. For every block length $a$, the distribution $P_a$ chosen in~\eqref{eq:dominate} is feasible in~\eqref{eq:deepdef} and satisfies $u_j\le v_{j,a}(P_a)\le H(P_a)/a$ for all $j$. Taking the infimum over $a$ gives $\CP(r)\le h_*(r)-r$.

We need a single-read mutual information strictly above $r$ with as little loss of entropy as possible. Fix $0<\delta<1$. For each block length, mix a maximizing law in~\eqref{eq:deepdef} with a maximizer of $v_{1,a}$ using weights $1-\delta,\delta$, respectively. By concavity and~\eqref{eq:dominate}, the resulting law satisfies
\[
 H(P_a)/a\ge(1-\delta)h_*(r),\qquad
 v_{1,a}(P_a)\ge r+\delta(c_1-r).
\]
Choose $a$ large enough that $\hg(a\mu)/a<\delta(c_1-r)/2$. Lemma~\ref{lem:preserve} supplies a fixed, sufficiently large $j$ and one profile with $j(u_1-r)>2$ and $u_j\ge(1-\delta)h_*(r)-\delta$. All counts at least $j$ contribute at least $[u_j-r]_+$. Let $\lambda\to\infty$ and then $\delta\downarrow0$. For $r\ge c_1$ Theorem~\ref{th:gap} gives zero pooled capacity.

For each block length $a$, the feasible set in~\eqref{eq:deepdef} is compact and nonempty. The maximum normalized entropy is at most $2$, and only the uniform law on $\X^a$ attains $2$. Thus the infimum $h_*(r)$ equals $2$ if and only if the uniform distribution is feasible for every $a$, or equivalently $r\le i_{\rm unif}$. Finally, evaluating~\eqref{eq:peak} at $r=c_1$ and using the limit of the grouped capacity gives the maximum gain.
\end{proof}

Appendix~\ref{app:cases} exhibits a deletion channel with $i_{\rm unif}<c_1$, for which the gain persists at large mean coverage.

\section{Error and Correct-Decoding Exponents}\label{sec:exponents}

By Theorems~\ref{th:cap} and~\ref{th:sync}, independent Poisson sampling and a fixed number of uniform draws with replacement yield the same capacity at the same mean coverage. They affect decoding probabilities differently. Under Poisson sampling, an unusually small total number of reads can cause a decoding error below capacity, while an unusually large total can permit correct decoding above capacity. Fixing the total eliminates both fluctuations. We use the conditional coding bounds of Section~\ref{sec:proof} to compare the optimal error and correct-decoding exponents under the two sampling laws.

For either a memoryless or a random-string channel, fix $\Obs,r$ and let $F=\lceil2^{MLR}\rceil$. Among all codes with $F$ messages, denote the minimum average error probability by $\estar$ and the maximum average probability of correct decoding by $\pstar=1-\estar$. Define
\begin{equation}\label{eq:exps}
 \Ee(R)=\lim\frac{-\log\estar}{M},\qquad
 \Es(R)=\lim\frac{-\log\pstar}{M}.
\end{equation}
We normalize by the number of strands because deviations of the empirical read-count distribution occur on the exponential scale $M$. Write $C=\CD(r)$ and $f_j(u)=f_{\Obs,j}(u,r)$. To specify the rate intervals, let $j_-=\min\supp p$ and define
\[
 d_j^\star=\max_{u\in\U}f_j(u),\qquad T=d_{j_-}^\star,\qquad
 S_*=\sup_{j:p_j>0}d_j^\star.
\]
Thus $T$ and $S_*$ are the minimum and the supremum, respectively, of $d_j^\star$ over the support of the read count. To describe fluctuations in both information and read count, define, for real $t,v$ such that $\E2^{vN}<\infty$,
\begin{align}
 \ell_u(t,v)&=\log\sum_{j\ge0}p_j2^{t f_j(u)+vj},\nonumber\\
 \Lambda(t,v)&=\max_{u\in\U}\ell_u(t,v).\label{eq:mgf}
\end{align}
Superscripts $+$ and $-$ indicate replacement of $f_j$ by $f_j^+$ or $f_j^-$ from \eqref{eq:Z}.

\Needspace{8\baselineskip}
\subsection{Independent Read Counts}
\begin{samepage}
\Needspace{4\baselineskip}
\begin{theorem}[Independent sampling]\label{th:exp}
Let the read counts be independent and identically distributed with finite mean. For $\Pool$, assume in addition that $\E2^{sN}<\infty$ for some $s>0$. Then
\begin{equation}\label{eq:err}
 \Ee(R)=\sup_{u\in\U,\,t\ge0}\{-tR-\ell_u(-t,0)\},
 \qquad T<R<C .
\end{equation}
For $0<R<T$, $\Ee(R)=\infty$ under the same assumptions. For either receiver, a finite mean~suffices~for
\begin{equation}\label{eq:succ}
 \Es(R)=\sup_{t\ge0}\{tR-\Lambda(t,0)\},
 \qquad C<R<S_* .
\end{equation}
For $R>S_*$, $\Es(R)=\infty$.
\end{theorem}
\end{samepage}

The order of optimization differs for the two exponents. Below capacity, \eqref{eq:err} allows the same profile in every row. Above capacity, \eqref{eq:succ} first takes the upper envelope of the log moment generating functions and then optimizes over the tilt parameter $t$. If two functions attaining the envelope at the optimum have different slopes, the envelope is not differentiable there. It may then be necessary to use two different profiles across the rows. Appendix~\ref{app:ind} proves the theorem and gives examples illustrating the need to mix profiles and the role of the tail condition on the~read~counts.

\subsection{Uniform Sampling With a Fixed Number of Draws}\label{sec:budget}

Fix $\lambda>0$ and let $p=\Pois(\lambda)$. Conditioning independent Poisson counts on $S=n=\lfloor\lambda M\rfloor$ gives uniform sampling with replacement for a fixed number of draws. We use the superscript~$\mathrm{fix}$ for the corresponding exponents. The constraint on the empirical mean changes the upper endpoint of the rate interval for the correct-decoding exponent to
\begin{equation}\label{eq:slambda}
 S_\lambda=\sup_{a:\,\E_a N=\lambda,\ |\supp a|<\infty}
                  \sum_j a_j d_j^\star ,
\end{equation}
where $a$ ranges over finitely supported distributions on the nonnegative integers. Thus $S_\lambda$ is the upper concave envelope of $d_j^\star$ evaluated at $\lambda$. A supporting line there majorizes every $d_j^\star$. Averaging this line under $p$ shows that $C\le S_\lambda\le S_*$.

\begin{samepage}
\Needspace{4\baselineskip}
\begin{theorem}[Fixed total number of reads]\label{th:fixed}
For a fixed total of uniform draws, the following exponents are expressed in terms of the Poisson log moments \eqref{eq:mgf}. For $0<R<C$,
\begin{equation}\label{eq:fixederr}
 E_{\rm e}^{\rm fix}(R)=\sup_{\substack{u\in\U,\,t\ge0\\v\in\mathbb R}}
 \{-tR+v\lambda-\ell_u(-t,v)\}.
\end{equation}
For $C<R<S_\lambda$,
\begin{equation}\label{eq:fixedsucc}
 E_{\rm s}^{\rm fix}(R)=\sup_{t\ge0,\,v\in\mathbb R}
 \{tR+v\lambda-\Lambda(t,v)\}.
\end{equation}
For $0<R<C$, we have $E_{\rm e}^{\rm fix}(R)>\Ee(R)$, and for $C<R<S_\lambda$, we have $E_{\rm s}^{\rm fix}(R)>\Es(R)$. The exponents on the right are those for independent Poisson sampling. If $R>S_\lambda$, then $\pstar=2^{-\Theta(ML)}$.
\end{theorem}
\end{samepage}

Setting $v=0$ recovers the two exponents for independent Poisson sampling. In that case the tilt associated with an error reduces the mean read count, whereas the tilt associated with correct decoding increases it. Restoring the mean to $\lambda$ strictly increases the cost of both deviations. Appendix~\ref{app:budget} proves these claims by a change of measure on the event $\{S=n\}$.

\section{Finite Pools and the Long-Strand Limit}\label{sec:fixedM}

So far both the strand length and the number of strands have tended to infinity. With a fixed number of strands and given read counts, the number of possible groupings is independent of the strand length. We first use this observation to bound the information gain and the size of a subcode at finite strand lengths. We then show that the two channels have the same outage capacity for a fixed pool.

\subsection{Comparison at Finite Strand Lengths}

Suppose that each strand is read exactly $n\ge1$ times. Counting each occurrence of a read separately, the number of partitions of the $nM$ reads into $M$ unlabeled groups of size $n$ is
\begin{equation}\label{eq:partcount}
 K_{M,n}=\frac{(nM)!}{(n!)^M M!}.
\end{equation}
Repeated read values can cause distinct partitions to give the same grouped output. Since $\mathcal Y_{\Pool}$ is a function of $\mathcal Y_{\Grp}$, for any code and any read channel we have
\begin{equation}\label{eq:finiteinfo}
 I(W_{\rm f};\mathcal Y_{\Grp})-I(W_{\rm f};\mathcal Y_{\Pool})
 =I(W_{\rm f};\mathcal Y_{\Grp}\mid\mathcal Y_{\Pool})\le\log K_{M,n}.
\end{equation}
The same count also gives a subcode construction. Running the grouped decoder once for every possible grouping produces a list of messages. For fixed $M,L,n$, let $F_\Obs^*(\epsilon)$ denote the largest number of equiprobable messages that can be transmitted with average error probability at~most~$\epsilon$.

\begin{samepage}
\Needspace{4\baselineskip}
\begin{proposition}[Subcode bound for pooled reads]\label{prop:list}
For $0\le\epsilon<1$ and $0<\delta<1-\epsilon$,
\begin{equation}\label{eq:subcode}
 \log F_\Pool^*(\epsilon+\delta)\ \ge\
 \log F_\Grp^*(\epsilon)-\log K_{M,n}-\log(1/\delta).
\end{equation}
\end{proposition}
\end{samepage}
\begin{proof}
Consider a code for the grouped channel with $F$ messages and average error probability at most $\epsilon$, and fix its deterministic decoder. The list above contains at most $K=K_{M,n}$ messages. Since the true grouping is among those tested, the transmitted message is absent from the list with probability at~most~$\epsilon$.

Select a subset of $F'=\lceil\delta F/K\rceil$ messages uniformly from the $F$ messages. Output the unique message in the intersection of the subset and the list, declaring an error if the intersection is empty or contains more than one message. Averaging over the subset and a uniformly selected transmitted message in it leaves the probability of omission unchanged. Given the transmitted message and the output, the other $F'-1$ members of the subset are drawn uniformly from the remaining $F-1$ messages. If $K=1$, the list contains at most one message, so a collision is impossible. If $F<K$ or $F=1$, then $F'=1$ and again no collision is possible. Assume $F\ge K>1$. When the transmitted message is on the list, the union bound gives a collision probability of at most
\[
 \frac{(K-1)(F'-1)}{F-1}\le \delta .
\]
Here we used $F'-1<\delta F/K$ and $F(K-1)\le K(F-1)$. Thus some subcode has size at least $\delta F/K$ and average error probability at most $\epsilon+\delta$.
\end{proof}

For fixed $n$ and growing $M$, Stirling's formula gives $\log K_{M,n}/(ML)=(n-1)r_L+O_n(1/L)$. The leading term agrees with the first upper bound in \eqref{eq:bound}.

\subsection{Outage Capacity for a Fixed Number of Strands}

For fixed $M,n$, the cost per symbol of enumerating the groupings vanishes as $L\to\infty$. Now keep $M$ fixed but allow random, possibly dependent read counts. Assume the count vector is independent of the input, has a fixed joint law, and is finite almost surely in every coordinate. For $0\le\epsilon<1$, relax the reliability requirement to $\limsup P_{\rm e}\le\epsilon$. We call the supremum of the achievable rates under this requirement the $\epsilon$-capacity.

\begin{samepage}
\Needspace{4\baselineskip}
\begin{proposition}[Capacity of a fixed pool]\label{prop:pool}
Let $Z=M^{-1}\sum_{i=1}^M u^{(i)}_{N_i}$. The $\epsilon$-capacity of either~channel~is
\begin{equation}\label{eq:quantile}
 \sup_{(u^{(1)},\ldots,u^{(M)})\in\U^M}
 \ \sup\{x:\Pr(Z<x)\le\epsilon\}.
\end{equation}
\end{proposition}
\end{samepage}
\begin{proof}
Fix the row profiles and a feasible $x$ in~\eqref{eq:quantile}. Take $R<\tau<x$. On $\max_iN_i\le K$, the number of count vectors and associated assignments of reads to labeled rows is at most $(K+1)^M M^{KM}$, independent of $L$. We can test them all.

Generate the rows independently under the prescribed laws. For each assignment, test each file using the product of the row likelihoods divided by the product of the output marginals. For a memoryless channel, the normalized log ratio under the true assignment converges in probability to $Z$. For any incorrect file and assignment, the ratio has conditional mean at most $1$. With threshold $2^{ML\tau}$, false alarms vanish because $\tau>R$. Since $\tau<x$, misses also vanish on $Z\ge x$ when all counts are at most $K$.

For random-string channels, choose a dominating block law for each row by~\eqref{eq:dominate}. Under the true cuts and assignment the normalized log ratio is at least $Z-o_{\Pr}(1)$. Choose the block length so that enumerating cuts costs less than $\tau-R$. For fixed $M,K$, the probability of an excessively long read vanishes by Section~\ref{sec:sync}. In either model, let $K$ grow along a diagonal sequence. For each $K$, choose the block length if needed and then take $L$ large. The limiting error probability is at most $\Pr(Z<x)\le\epsilon$.

For the converse, reveal the counts and source indices. Given the counts, use a uniform type description and the product of the corresponding output reference laws. On $\max_iN_i\le K$, applying the concentration bound of Section~\ref{sec:bag} to labeled rows bounds the normalized log likelihood ratio by $Z+o_{\Pr}(1)$ uniformly over files. The row types determine the profiles. For random-string channels, reveal the cuts and suffixes and apply~\eqref{eq:compare} with arbitrarily small fixed~slack.

If the rate exceeds~\eqref{eq:quantile}, take $x$ strictly between the two values. Then $\Pr(Z<x)>\epsilon$ for all row profiles. By Fatou's lemma this probability is lower semicontinuous on the compact set $\U^M$, so its minimum is $\epsilon+\xi$ for some $\xi>0$. Choose $K$ with $\Pr(\max_iN_i>K)<\xi/2$. A normalized threshold strictly between $x$ and the rate in~\eqref{eq:test} gives $\liminf P_{\rm e}\ge\epsilon+\xi/2$, a contradiction.
\end{proof}

Set $\epsilon=0$. For i.i.d. counts, all counts equal $j_-$ with positive probability, bounding capacity by $c_{j_-}$. An input optimal for $j_-$ in every row attains this bound. For $n\ge1$ uniform draws with replacement, all $n$ draws select a specified strand with probability $M^{-n}>0$. The resulting upper bound $c_n/M$ is attained by writing the same codeword on every strand.

\section{Conclusion}\label{sec:discussion}

We studied how read grouping affects the capacity of DNA storage channels. For a discrete memoryless read channel with input law $P$, a strand read $j$ times contributes $a_j=[I_j(P)-r]_+$ to the rate with grouping and $\min\{a_j,ja_1\}$ with pooling. Joint decoding of all reads achieves the pooled capacity without prior clustering.

If $c_*=c_1$, the two capacities coincide for all $r$. If $c_*>c_1$, grouping strictly increases capacity exactly for $r_0<r<c_*$. In particular, $0<\CP(r)<\CG(r)$ for $r_0<r<c_1$. At $r=c_1$ the pooled capacity falls to zero and the gain reaches its unique maximum $\Delta(c_1)=\CG(c_1)$.

We extended the capacity formulas to random-string channels with synchronization errors by bounding the mutual information lost when block boundaries are hidden. At equal mean coverage, independent Poisson sampling and a fixed number of uniform draws with replacement yield the same capacity $C$. Fixing the total strictly increases the optimal error exponent for $0<R<C$ and the optimal correct-decoding exponent for $C<R<S_\lambda$.

\Needspace{7\baselineskip}
\appendix

\section{Proof of Lemma~\ref{lem:preserve}}\label{app:markers}

To establish~\eqref{eq:manydata} and~\eqref{eq:onedata} for the same input law, we insert markers between data segments. We first locate the segments and then identify their contents. Cuts selected using the entire read can depend on the data. To preserve independence, we introduce ideal cuts that depend only on the marker outputs. We show that the two sets of cuts agree with high probability and analyze the data between ideal cuts under the original law.

\subsection{Input Construction and Marker Detection}

Fix $a,P_a$ and the channel. For constants $K,D>0$ to be chosen later, set
\begin{align*}
 b&=a\left\lfloor\frac{(\ln j/K)^3}{a}\right\rfloor,\qquad
 \ell=\lceil D\ln j\rceil,\\
 n&=j^2,\qquad T=nb+2(n+1)\ell .
\end{align*}
Draw independent blocks from $P_a$, each of length $a$, and group every $b/a$ blocks into a data segment. This gives $n$ independent segments of length $b$. Insert a marker $A^\ell B^\ell$ between consecutive segments and at both ends of the sequence. Order the four letters by their expected relative frequencies in a data block. The three successive gaps sum to at most $1$, so two distinct letters $A,B$ have frequencies differing by at most $1/3$.

Put $\rho=(1-d)(1-4s/3)$ and $\alpha=|\rho|/\mu>0$. Score an output letter $y$ by
\[
 \operatorname{sgn}(\rho)(\ind_{\{y=A\}}-\ind_{\{y=B\}}).
\]
The ratio of expected total score to expected output length is $\alpha$ in an $A$ run, $-\alpha$ in a $B$ run, and $\gamma$ with $|\gamma|\le\alpha/3$ in a data segment. Set $w=\lfloor\mu\ell/8\rfloor$. At each candidate cut, take a window of length $w$ on either side. Call the cut a hit if both windows are complete, the mean score on the left is at least $\alpha/2$, and the mean on the right is at most $-\alpha/2$.

\Needspace{6\baselineskip}
Call a marker run or a data segment a part. With probability at least $1-O(njb^2e^{-c\ell})$ for some $c>0$, both of the following statements hold in all~$j$~traces.
\begin{enumerate}[label=(\roman*)]
\item Each part emits at least $4w$ symbols.
\item In any interval of at most $w$ output symbols inside a part, the absolute difference between the total score and the part's ratio times the interval length is at most $\alpha w/24$.
\end{enumerate}

Each input symbol produces an output of length between $0$ and $2$ with mean $\mu$. Applying Hoeffding's inequality to the total output length of each part proves~(i). For~(ii), take an input unit to be a single symbol in a run and a block of $a$ symbols in a data segment. The corresponding mean output lengths are $\mu$ and $a\mu$. Cover the interval in question by outputs of complete input units. The two end units introduce an error of $O(a)$.

For at most $Cw$ units, subtract from each unit's score the product of its output length and the score ratio of its part. The resulting centered variables are independent and bounded within a trace. A deviation of order $w$ therefore has probability $e^{-\Omega(w)}$. For more than $Cw$ units and sufficiently large $C$, the probability that their total output length is at most $w+O(a)$ is itself $e^{-\Omega(w)}$. Take a union bound over the $O(b^2)$ input intervals in each part, all parts, and all~$j$~traces.

On this event every true transition from an $A$ run to a $B$ run is a hit. Each window crosses at most one part boundary. A left window missing all $A$ runs has mean at most $\alpha/3+2\alpha/24<\alpha/2$. Similarly the right window of a hit must meet a $B$ run. Since each part has length at least $4w$, the two runs belong to the same marker, the hit is within $w$ of their transition, and both windows are contained in that marker. Group consecutive hits whose gaps are at most $2w$. Each marker gives one such group, separated from the next by more than $2w$. Cut at the rounded midpoint of the two extreme hits in each group.

To define the ideal cut of a marker, consider only hits whose two windows lie entirely within that marker's output and apply the same midpoint rule. If there are no such hits, use the start of the marker output. The argument above shows that under~(i) and~(ii) all observable cuts agree with their ideal counterparts. For each fixed $K$, taking $D$ sufficiently large makes the exceptional probability $O(j^{-2})$.

\subsection{Length of the Random Prefix}

The portion of the marker output to the right of the ideal cut becomes the random prefix of the next data segment. Denote its length by $P$. We first show that $P/\ell$ converges in probability to $\mu$. Applying Hoeffding's inequality within each run and taking a union bound over its prefixes shows that the maximum absolute difference between the cumulative score and the score ratio times the cumulative output length is $o_{\Pr}(\ell)$. Cutting inside the output of one symbol changes the score by only $O(1)$. Thus, at a signed offset $h$ from the true transition with $|h|\le w$, the smaller of the left-window mean and the negative of the right-window mean is
\[
 \alpha(1-2|h|/w)+o_{\Pr}(1)
\]
uniformly in $h$. The extreme hits are therefore at $-w/4+o_{\Pr}(\ell)$ and $w/4+o_{\Pr}(\ell)$. Their midpoint differs from the transition by $o_{\Pr}(\ell)$, while the second run has length $\mu\ell+o_{\Pr}(\ell)$. This proves the claim.

The observation between successive ideal cuts consists of a random prefix, the data output, and a random suffix. The two padding strings come from different markers and are independent of the data. For each fixed segment the padded observations are conditionally independent across traces given the segment. The proof below uses this marginal law for one segment at a time.

\subsection{Distinguishing Padded Data Segments}

For two distinct strings $x,x'\in\X^b$ choose a letter $a_0$ whose indicator strings differ. For complex~$z$~set
\begin{align*}
 T_z(y)&=\sum_{i=1}^{|y|}(\ind_{\{y_i=a_0\}}-1/4)z^{i-1},\\
 g(z)&=(d+(1-d)z)(1-t+tz),
\end{align*}
where $g$ is the probability generating function of the output length of one symbol. Write the difference of the two indicator sequences as a polynomial and factor out the lowest power with a nonzero coefficient to obtain
\[
 w^hQ(w)=\sum_{i=1}^b
 (\ind_{\{x_i=a_0\}}-\ind_{\{x'_i=a_0\}})w^{i-1},\qquad |Q(0)|=1.
\]
The difference between the two expectations of $T_z$ on padded segments equals
\begin{equation}\label{eq:padding}
 \rho\,\E z^P\,g(z)^h Q(g(z)).
\end{equation}
The mean prefix contributions cancel. The random shift by the prefix length multiplies the data term by $\E z^P$. The two inputs give the same distribution of the data output length, so the mean suffix contributions cancel as well. Each independently appended uniform symbol has mean zero after centering. Conditional on survival, substitution multiplies the difference of the means by $1-4s/3$. Averaging over deletions yields $(1-d)(1-4s/3)=\rho$, and each preceding input symbol contributes a factor $g(z)$.

To lower-bound the absolute value in~\eqref{eq:padding}, we first estimate the polynomial $Q$. Set $\theta=b^{-1/3}$ and $\zeta(v)=1/4+(3/4)e^{iv}$. Since $|Q(0)|=1$ and all coefficients have magnitude at most $1$, we have $|Q(1/4)|\ge2/3$. For $0<|v|\le\pi$,
\[
 |Q(\zeta(v))|\le (1-|\zeta(v)|)^{-1}=O(v^{-2}).
\]
Thus the integral of the positive part of $\ln|Q(\zeta(v))|$ over $[-\pi,\pi]$ is uniformly bounded. The mean value inequality for $\ln|Q|$ bounds its average over the circle below by $\ln|Q(1/4)|$. Hence the integral of the negative part is also uniformly bounded. There exists $|v|\le\theta$ such that $|Q(\zeta(v))|\ge\exp(-C/\theta)$, where $C$ is independent of the pair of strings.

Since $g(1)=1$ and $g'(1)=\mu>0$, an analytic inverse exists near $1$. For $|v|\le\theta$, put $z=z(v)=g^{-1}(\zeta(v))$. Uniformly on this interval, $z=1+3iv/(4\mu)+O(v^2)$ and $|\ln|z||+|\ln|\zeta(v)||=O(\theta^2)$. Also, $0\le P\le4\ell$, $\ell\theta=O(1)$, and $\ell\theta^2=o(1)$, and $P/\ell$ converges in probability to $\mu$. With $\operatorname{Log}$ denoting the analytic logarithm near one, we obtain
\[
 \sup_{|v|\le\theta}
 \left|\E\exp\big((P-\mu\ell)\operatorname{Log}z\big)-1\right|\longrightarrow0 .
\]
Indeed, the supremum over $v$ of the absolute value of the exponent is at most $C\ell\theta|P/\ell-\mu|$. For fixed $K,D$ this quantity is bounded and tends to zero in probability. Since $|z^{\mu\ell}|$ tends uniformly to $1$, for all sufficiently large $j$ we have $|\E z^P|\ge1/2$.

As $h\le b$ and $|y|\le2b+8\ell$, the absolute difference in \eqref{eq:padding} is at least $\exp(-C_1b^{1/3})$, and $|T_z(y)|\le\exp(C_2b^{1/3})$. The constants are independent of $K,D$ once $j$ is sufficiently large, since $\ell=o(b)$. Use the real or imaginary component with the larger separation and compare its sample mean to the midpoint of the two expectations. Hoeffding's inequality bounds the pairwise~error~by
\[
 2\exp\{-j\exp(-C_3 b^{1/3})\}.
\]
Choose $K>2C_3$ and then choose $D$ as required for marker detection. This gives $j\exp(-C_3b^{1/3})\ge\sqrt j$. For each segment, select the word that wins every pairwise comparison and declare an error if there is no such word. There are fewer than $4^b$ competitors per segment. Since $\ln(n4^b)=O((\ln j)^3)$, a union bound over all segments and their competitors gives an error probability of $o(j^{-2})$ with the ideal cuts. Adding the probability that the cuts disagree gives a block error probability of $O(j^{-2})$.

\subsection{Mutual Information Bounds for a Common Input Law}

The input of length $T$ consists of $nb/a$ independent data blocks and deterministic markers. Fano's inequality gives
\[
 v_{j,T}\ge\frac{nb}{T}\frac{H(P_a)}a-O(j^{-2})-1/T .
\]
Consider one read under the same input law. If the output lengths of all data blocks and markers are revealed, the mutual informations of the data blocks add. By~\eqref{eq:blockprofile}, each data block of length $a$ contributes $a v_{1,a}(P_a)$ bits, for a total of $(nb/a)\,a v_{1,a}(P_a)=nb\,v_{1,a}(P_a)$. Hiding the lengths costs at most their joint entropy, which is at most $(nb/a)\hg(a\mu)+(n+1)\hg(2\ell\mu)$. Dividing by~$T$~gives
\[
 v_{1,T}\ge\frac{nb}{T}\left(v_{1,a}(P_a)-\frac{\hg(a\mu)}a\right)
       -\frac{n+1}{T}\hg(2\ell\mu).
\]
For each fixed $j$, apply \eqref{eq:compare} once to this length-$T$ law. The additional cost on both coordinates is at most $j\hg(T\mu)/T$. Since $n=j^2$ and $\ell/b=O((\ln j)^{-2})$, the two inequalities yield~\eqref{eq:manydata}~and~\eqref{eq:onedata}. \qed

\section{Strict Increase of Repeated-Read Capacity}\label{app:strict}

We show that every random-string channel with $c_1>0$ and $\min_x R_x(\varnothing)>0$ satisfies $c_{k+1}>c_k$. Fix $k\ge1$. By~\eqref{eq:compare}, it suffices to find a block length $b$ and an input law for which the first $k$ reads provide at least $bc_k$ bits of mutual information and one more read adds more information than is lost by hiding the block boundaries.

Each symbol has positive probability of producing the empty string. Thus the joint distribution of $k$ reads at a position has a common all-empty component. Write
\[
 R_x^{\otimes k}=(1-\sigma)\delta_{\varnothing^k}+\sigma A_x,\qquad 0<\sigma<1.
\]
Call a position active if its output is drawn from $A_x$. Change the probability of activating each position independently to $z$. For an input block of length $b$, denote the maximum mutual information between the block and the $k$ outputs by $K_b(z)$. An inactive position produces only empty strings, and the decoder does not see which positions are active. The original channel corresponds to $z=\sigma$. Set $K_0(\sigma)=0$ and $B_b=\hg(b\mu)+\log(b+1)$. By~\eqref{eq:dominate} and~\eqref{eq:compare}, for~$0\le m\le b$,
\[
 mc_k\le K_m(\sigma)\le mc_k+k B_b .
\]
For $0<z<\sigma$, realize the $z$ channel by first retaining each input position independently with probability $z/\sigma$ and then applying the $\sigma$ channel to the retained subsequence. Revealing the selection mask as in deletion-channel scaling~\cite{rahmati} gives, for $J\sim\Bin(b,z/\sigma)$,
\[
 K_b(z)\le\E K_J(\sigma)\le (bz/\sigma)c_k+kB_b .
\]

Fix an input law attaining $K_b(\sigma)$. Let $f(l)$ be its mutual information conditional on exactly $l$ activations. Given their number, the active positions form a uniform subset independent of the activation parameter. For all sufficiently large $b$ we can therefore use the same $f$ for
\[
 U\sim\Bin(b,\sigma),\qquad V\sim\Bin(b,z),\qquad z=\sigma-b^{-1/2}.
\]
The activation count is independent of the input. Revealing it adds at most $\log(b+1)$ bits. Hence $\xi=\E f(U)\ge K_b(\sigma)\ge bc_k$ and $\E f(V)\le K_b(z)+\log(b+1)$, giving
\begin{equation}\label{eq:shift}
 \xi-\E f(V)\ge \sqrt b\,c_k/\sigma-(k+1)B_b=\Omega(\sqrt b).
\end{equation}
To convert the difference of the means into a lower bound on deviations under the original law, put $\mathcal R(l)=\Pr(V=l)/\Pr(U=l)$. A direct calculation with the binomial probabilities gives
\begin{align*}
 \E\mathcal R(U)^4
 &=\left(\frac{z^4}{\sigma^3}
 +\frac{(1-z)^4}{(1-\sigma)^3}\right)^b\\
 &=(1+O(b^{-1}))^b=O(1),
\end{align*}
since the linear terms in $z-\sigma$ cancel. For $D(l)=[\xi-f(l)]_+\le b\kappa$, H\"older's inequality and~\eqref{eq:shift}~now~give
\begin{align*}
 \Omega(\sqrt b)&\le\E[\mathcal R(U)D(U)]\\
 &\le(\E\mathcal R(U)^4)^{1/4}
        (b\kappa)^{1/4}(\E D(U))^{3/4}.
\end{align*}
It follows that $\E D(U)=\Omega(b^{1/3})$.

Take two batches of $k$ reads, independent given the input, with independent activation counts $U,U'$. Let $I_l$ denote the mutual information in $l$ ordinary reads under this same block law. Conditional on both counts the joint information dominates the information in either batch, since the other count is independent of that batch and the input. Hiding the counts and applying Jensen's inequality over $U'$ gives
\begin{align*}
 I_{2k}&\ge\E\max\{f(U),f(U')\}-2B_b\\
 &\ge \E\max\{f(U),\xi\}-2B_b
 =\xi+\E D(U)-2B_b .
\end{align*}
Since $I_k=K_b(\sigma)\le\xi$ and $B_b=O(\log b)$, the additional $k$ reads together contribute at least $\Omega(b^{1/3})$ bits of mutual information. By discrete concavity, the first increment is at least the average of the $k$ increments. Thus
\[
 I_{k+1}-I_k\ge (I_{2k}-I_k)/k=\Omega(b^{1/3}).
\]
Choose one sufficiently large $b$ so that this gain exceeds $(k+1)\hg(b\mu)$. Applying \eqref{eq:compare} at that block length gives
\[
 bc_{k+1}\ge I_{k+1}-(k+1)\hg(b\mu)>I_k\ge bc_k .
\]
It follows that $c_{k+1}>c_k$.\qed

\section{Proof of Theorem~\ref{th:exp}}\label{app:ind}

\subsection{Error Probability Below Capacity}

Use~\eqref{eq:direct} to construct a code with the same profile $u$ in every row. First bound the upper tail of the total read count $S$. If $\E2^{sN}<\infty$ for some $s>0$, then
\[
 \Pr\{S>M\sqrt L\}\le 2^{-sM\sqrt L}(\E2^{sN})^M=2^{-\omega(M)} .
\]
The grouped receiver knows the group sizes and can discard every group containing more than $K$ reads before testing. At most $KM$ reads remain, so no exponential moment assumption is needed. For either channel and any $t\ge0$,
\[
 \Pr\{Z^-<R+\eta\}\le 2^{M(t(R+\eta)+\ell_u^-(-t,0))}.
\]
Take the storage limit first, then $K\to\infty$ and $\eta\downarrow0$, and finally optimize over $u,t$. This gives the lower bound on $\Ee$ in \eqref{eq:err}. For $R<T$ choose an optimizer at $j_-$, use $f_j(u)\ge T$ on the support, and~let~$t\to\infty$.

To prove the reverse inequality, we lower-bound the probability of $\{Z^+(w)\le R-\eta\}$ separately for each file and then average over the files using~\eqref{eq:conv}. Take $x=R-2\eta>T$ and $K\ge j_-$, and denote the row profiles in~\eqref{eq:conv} by $u_i=u^{(i)}(w)$. For row $i$, let $t_i$ maximize $-tx-\ell_{u_i}^+(-t,0)$ over $t\ge0$. Keeping only the $j_-$ term in the moment bounds the objective from above by $-t(x-T)-\log p_{j_-}$. Since the objective vanishes at $t=0$, all maximizers lie in a common compact interval for $x$ sufficiently close to $R$. Keep the counts independent and change their laws to
\[
 q_i(j)=p_j2^{-t_i f_j^+(u_i)-\ell^+_{u_i}(-t_i,0)} .
\]
The first-order condition gives $\E_{q_i}f^+_{N_i}(u_i)\le x$, with equality for $t_i>0$. In either case the maximum equals $D(q_i\|p)$, where $D$ denotes relative entropy in bits. Under $\bigotimes_i q_i$, consider the joint event
\begin{equation}\label{eq:change}
 Z^+\le R-\eta,\qquad
 \sum_i\log\frac{q_i(N_i)}{p_{N_i}}\le\sum_iD(q_i\|p)+M\eta .
\end{equation}
The summands are uniformly bounded, so Chebyshev's inequality gives this event probability $1-O(M^{-1})$ uniformly over files. Changing back to $p$ gives
\[
 \Pr_p\{Z^+\le R-\eta\}
 \ge (1-O(M^{-1}))\,2^{-\sum_iD(q_i\|p)-M\eta}.
\]
Averaging these lower bounds over equiprobable files and applying~\eqref{eq:conv} gives a lower bound on the average error probability. The row divergences are uniformly bounded, so the remainder $2^{-\Omega(ML)}$ does not affect the exponent. Bound each divergence by the supremum of the objective over $\U$ and the compact interval above. Since $0\le f_j^\pm\le\kappa$, the log moment generating functions converge uniformly on this domain as $K\to\infty$. Letting $\eta\downarrow0$ proves the reverse inequality~in~\eqref{eq:err}.

\subsection{Probability of Correct Decoding Above Capacity}

For each $t\ge0$ the probability in \eqref{eq:conv} is at most $2^{-M(t(R-\eta)-\Lambda^+(t,0))}$ for every file. Taking the same sequence of limits proves the lower bound on $\Es$. For $R>S_*$ use $\Lambda(t,0)\le tS_*$ and~let~$t\to\infty$.

Fix $C<R<R'<S_*$. The function $tR'-\Lambda(t,0)$ has right derivative $R'-C>0$ at zero. There exist a read count $j$ with $p_j>0$ and a profile $u$ such that $f_j(u)>R'$. Hence the function tends to $-\infty$ as $t\to\infty$ and attains its maximum at a finite $t_*>0$. Call a profile active if $\ell_u(t_*,0)=\Lambda(t_*,0)$.

The envelope need not be differentiable at $t_*$. Its left and right derivatives are the minimum and maximum of the derivatives of the active functions, respectively. For the right derivative, evaluating any active function at $t_*+h$ gives the lower bound. For the upper bound, choose a maximizer at $t_*+h$ and pass to a convergent subsequence as $h\downarrow0$. Its limit is active, and boundedness of $f_j$ gives joint continuity of the derivatives on compact parameter intervals. The left derivative and the right derivative at zero follow by the same argument. By optimality of $t_*$, the value $R'$ lies between the two one-sided derivatives. Thus we can choose at most two active profiles $u_h$ and weights $\alpha_h$ such that
\[
 \sum_h\alpha_h\partial_t\ell_{u_h}(t_*,0)=R',\qquad
 \alpha_h\ge0,\qquad\sum_h\alpha_h=1.
\]

Assign profile $u_h$ to $\alpha_h M+O(1)$ rows and tilt their counts to $q_h(j)=p_j2^{t_*f_j(u_h)-\Lambda(t_*,0)}$. The average tilted contribution tends to $R'$ and the average divergence to $t_*R'-\Lambda(t_*,0)$. Choose $K$ large and $\eta$ small so that $Z^-\ge R+\eta$ with tilted probability tending to one. The tilt is bounded, so the mean count remains finite and $\Pr\{S\le M\sqrt L\}\to1$. Impose the second inequality of \eqref{eq:change} and return to the original law. From \eqref{eq:direct},
\[
 \pstar\ge2^{-M(t_*R'-\Lambda(t_*,0)+\eta+o(1))}
           -2^{-\omega(M)} .
\]
Let $\eta\downarrow0$ and then $R'\downarrow R$. The finite convex function on the right of \eqref{eq:succ} is continuous on $(C,S_*)$, which completes the proof. \qed

\subsection{An Example Requiring Two Profiles}\label{app:twopriors}

In this example, using one profile in every row gives a correct-decoding exponent strictly larger than the optimum. Consider the grouped channel of Example~\ref{ex:asym} with $p_1=3/4$, $p_2=1/4$, and $r=0.95$. Let $z$ be the probability of the third input symbol. For fixed $z$, symmetry and concavity imply that splitting the remaining mass equally maximizes both coordinates. The resulting contributions are
\[
 ([0.05-z]_+,\,[0.05+h_2(z/2)-2z]_+).
\]
On $[0,0.05]$ the maximum mean is $0.05+\tfrac14\log(1025/1024)$. On $[0.05,1]$ the positive moment is maximized at $z=2/17$, with pair $(0,b)$, $b=0.05+\log(17/16)$ and mean $b/4$. The first family has the larger maximum mean. Its largest contribution is strictly below $b$ since $0.05<2/17$. Its moment envelope therefore dominates at small positive $t$, and the second family's moment dominates for large $t$.

Consider a positive crossing $t$ of the two moment envelopes. The random variables $Y=2^{tf_N}$ associated with all active profiles have the same mean. In the second family $Y$ takes only the endpoint values $1$ and $2^{tb}$. In the first family, every active profile assigns positive probability to an interior value of $Y$. Strict convexity of $y\log y$ therefore gives a strictly larger derivative $\E[Y\log Y]/(t\E Y)$ of the log moment generating function for the second family. Any asymmetric maximizing input must have the same pair of contributions as its symmetrization, since a strict increase in either coordinate would increase the moment.

Choose $R$ strictly between the largest active derivative in the first family and the derivative in the second. Convexity of $\Lambda$ and the fact that the tilted mean at finite $t$ is strictly below $b$ imply $C<R<S_*$. The crossing is the unique maximizer of $tR-\Lambda(t,0)$. At the crossing, every active function has derivative different from $R$ and every inactive function lies strictly below the envelope. Thus, for every $u$, we have $\sup_{t\ge0}\{tR-\ell_u(t,0)\}>\Es(R)$. The left-hand side is lower semicontinuous in $u$ on the compact set $\U$, so even its minimum strictly exceeds $\Es(R)$.

\subsection{A Read-Count Distribution With Zero Error Exponent for Pooled Reads}\label{app:tail}

Take a binary symmetric channel with crossover probability $0<\xi<1/2$ and $0<r<1-h_2(\xi)$. Let $p_j$ be proportional to $(j+1)^{-1-\beta}$ with $\beta>1$. The mean count is finite and $\CP>0$. We show that $\Ee(R)=0$ for every $0<R<\CP$.

Let $H_n$ be the histogram of $n$ independent draws from a full-support distribution $Q$ on a finite set, and let $\mathbf e_y$ be the unit vector at $y$. For a histogram $h$ of size $n+1$, the multinomial probabilities and the binomial variance give
\begin{align*}
 \frac{\Pr(H_n+\mathbf e_y=h)}{\Pr(H_{n+1}=h)}
 &=\frac{h_y}{(n+1)Q(y)},\\
 d_{\rm TV}(H_n+\mathbf e_y,H_{n+1})
 &\le\frac{1}{2\sqrt{(n+1)Q(y)}} .
\end{align*}
Condition on $b$ additional observations independent of $H_n$ and replace them one by one by independent $Q$ draws. The triangle inequality bounds the total variation cost by $b/(2\sqrt{(n+1)\min_y Q(y)})$.

Put $B=M^3\xi^{-L}$ and consider the event that $N_1\ge B$ and $\sum_{i>1}N_i\le2M\E N$. Integral comparison gives $\Pr(N_1\ge B)=\Theta(B^{-\beta})$. By Markov's inequality the second condition holds with probability at least $1/2$. The conditions are independent, so the event has probability $\Theta(B^{-\beta})=2^{-o(M)}$, where the last step uses $L=\Theta(\log M)$ for $r>0$. For any given file and count vector in this event, each output string of length $L$ has probability at least $\xi^L$ under the first row. By the preceding estimate, replacing all other reads by fresh reads of the first row changes the pooled output law by only $O(M^{-1/2})$ in total variation.

After replacement, the output law given the counts depends on the file only through its first row. That row takes at most $2^L$ values, so the probability of correct decoding is at most $2^L/F$. By the total variation bound, the conditional error probability under the original law also tends to one. The event has subexponentially small probability, so the error exponent is zero.

\Needspace{7\baselineskip}
\section{Proof of Theorem~\ref{th:fixed}}\label{app:budget}

Sampling a fixed number of times is equivalent to conditioning independent Poisson counts on $S=n$. Write $p=\Pois(\lambda)$ and $n=\lfloor\lambda M\rfloor$, and use the subscript $p$ for the law before conditioning.

\subsection{Probability Bounds for a Fixed Total}

To obtain lower bounds on the exponents, insert the factor $2^{v(S-n)}=1$ on $\{S=n\}$ into the exponential moment estimates in Appendix~\ref{app:ind}. For a common input profile,
\[
 \Pr_p\{Z^-<R+\eta\mid S=n\}
 \le\frac{2^{M[t(R+\eta)-vn/M+\ell_u^-(-t,v)]}}
          {\Pr_p(S=n)} .
\]
For the upper tail in \eqref{eq:conv} the corresponding numerator is at most $2^{M[-t(R-\eta)-vn/M+\Lambda^+(t,v)]}$. In both cases $t\ge0$ and $v\in\mathbb R$. The denominator is $\Theta(M^{-1/2})$. All Poisson exponential moments are finite, so the truncated log moments converge uniformly on compact parameter sets. Taking limits and optimizing gives the claimed lower bounds in \eqref{eq:fixederr} and \eqref{eq:fixedsucc}.

For $R>S_\lambda$, take a supporting slope $a$ such that $d_j^\star\le S_\lambda+a(j-\lambda)$. Since $d_j^\star\ge0$ for arbitrarily large $j$, we have $a\ge0$. At most $n/(K+1)$ rows have counts exceeding $K$. Thus $n/M\le\lambda$ gives, for every count vector of total $n$,
\[
 Z^+\le M^{-1}\sum_i d_{N_i}^\star+\frac{\kappa\lambda}{K+1}
      \le S_\lambda+\frac{\kappa\lambda}{K+1}.
\]
Choose $K$ large and $\eta$ small so that the upper bound is below $R-\eta$. Equation \eqref{eq:conv} and random guessing give $1/F\le\pstar\le2^{-\Omega(ML)}$.

\subsection{A Local Probability Estimate}

To apply the change of measure from Appendix~\ref{app:ind}, we must ensure that under the new law the probability of exactly $n$ reads is sufficiently large. Consider a triangular array of independent read counts whose probabilities at $0$ and $1$ are uniformly bounded away from zero and whose second moments are uniformly bounded. Suppose also that $\E S=\lambda M+O(1)$. Then for all sufficiently large $M$,
\begin{equation}\label{eq:local}
 \Pr(S=n)\ge c/\sqrt M
\end{equation}
where $c>0$ depends only on the stated bounds. To prove this, split off a fair Bernoulli component of common weight $\gamma>0$ from each distribution. Reveal the mixture indicators and the draws from the remaining components. The unrevealed sum has law $\Bin(B,1/2)$, where $B$ is the number of Bernoulli components selected.

Since $B$ concentrates around $\gamma M$ and the variance of the conditional mean of $S$ is at most $\Var S=O(M)$, we can choose a constant $A$ such that, with probability bounded away from zero, $B\ge\gamma M/2$ and the conditional mean is within $A\sqrt M$ of $n$. Stirling's formula bounds the corresponding binomial point probability below by $c'/\sqrt M$, proving~\eqref{eq:local}. Intersecting with finitely many further events, each with failure probability $O(M^{-1})$, preserves a lower bound of order $M^{-1/2}$.

\subsection{Reverse Inequality Below Capacity}

Take $x=R-2\eta>0$. Fix a file and write $u_i$ for the row profiles in~\eqref{eq:conv}. Maximize $-tx+v\lambda-\ell_{u_i}^+(-t,v)$ separately for each row. To bound the optimizing parameters, choose $0<\rho<\lambda$ and an integer $J$ large enough that $\kappa(\lambda+\rho)/J<x/2$. On $\{0,J\}$, take two distributions $a^\pm$ with means $\lambda\pm\rho$, respectively. Nonnegativity of the relative entropy of $a^\pm$ with respect to the tilted~law~gives
\[
 \ell_{u_i}^+(-t,v)\ge -t\E_{a^\pm}f^+
            +v(\lambda\pm\rho)-D(a^\pm\|p).
\]
Choosing the sign to match that of $v$ bounds the objective above by $\max_\pm D(a^\pm\|p)-tx/2-\rho|v|$. Thus all maximizers $(t_i,v_i)$ lie in a common compact set, uniformly in $K$, the file, and the choice of $x$ near $R$. Define
\[
 q_i(j)=p_j2^{-t_i f_j^+(u_i)+v_i j-\ell_{u_i}^+(-t_i,v_i)} .
\]
Optimality gives $\E_{q_i}N_i=\lambda$ and $\E_{q_i}f^+_{N_i}(u_i)\le x$, with equality in the latter for $t_i>0$. The divergence $D(q_i\|p)$ equals the corresponding maximum. Compactness and the Poisson tails give the uniform bounds in \eqref{eq:local} and bounded second moments of the log likelihood ratios. Each inequality in \eqref{eq:change} fails with probability $O(M^{-1})$. Intersect with $\{S=n\}$, use \eqref{eq:local}, change back to $p$, and divide by $\Pr_p(S=n)$. Uniformly over files,
\[
 \Pr_p(Z^+\le R-\eta\mid S=n)\ \ge\
 2^{-\sum_i D(q_i\|p)-M\eta-o(M)}.
\]
Apply \eqref{eq:conv} under the conditional law. Uniform convergence on the compact set permits $K\to\infty$ followed by $\eta\downarrow0$, proving \eqref{eq:fixederr}.

\subsection{Reverse Inequality Above Capacity}

Fix $C<R<R'<S_\lambda$. By~\eqref{eq:slambda}, a finitely supported law $a$ exists with $\E_a N=\lambda$ and $\sum_j a_jd_j^\star>R'$. Choose an integer $J>\lambda$. Denote the point mass at $j$ by $\delta_j$ and set $a^-=(1-\rho/\lambda)a+(\rho/\lambda)\delta_0$ and $a^+=(1-\rho/(J-\lambda))a+(\rho/(J-\lambda))\delta_J$. Their means are $\lambda-\rho$ and $\lambda+\rho$, respectively. For sufficiently small $\rho>0$, there is a $\delta>0$ such that $\sum_j a_j^\pm d_j^\star>R'+\delta$ for both distributions. For every $j$ and $t\ge0$, we have $\Lambda(t,v)\ge\log p_j+td_j^\star+vj$. Averaging under $a^+$ for $v\ge0$ and under $a^-$ for $v<0$ gives
\[
 tR'+v\lambda-\Lambda(t,v)\le C_0-t\delta-\rho|v|
\]
for a finite $C_0$. A maximizer $(t_*,v_*)$ therefore exists. At $t=0$ the largest value is zero by Jensen's inequality, whereas the derivative in the positive $t$ direction at the origin is $R'-C>0$. Hence $t_*>0$.

At this interior maximizer the vector $(R',\lambda)$ belongs to the convex hull of the gradients of the active $\ell_u$. Indeed, the directional derivative of $\Lambda$ is the largest active directional derivative by the compactness argument in Appendix~\ref{app:ind}, using Poisson moments to control the derivatives. A strict separating direction would therefore increase the objective. By Carath\'eodory's theorem at most three active profiles suffice to write
\[
 (R',\lambda)=\sum_h\alpha_h\nabla\ell_{u_h}(t_*,v_*),
 \qquad\alpha_h\ge0,\qquad\sum_h\alpha_h=1 .
\]
Assign profile $u_h$ to $\alpha_h M+O(1)$ rows and give the counts in this class the law
\[
 q_h(j)=p_j2^{t_* f_j(u_h)+v_* j-\Lambda(t_*,v_*)}.
\]
The mean total is $\lambda M+O(1)$, and the mean contribution per row tends to $R'$. The average divergence tends to $t_*R'+v_*\lambda-\Lambda(t_*,v_*)$. For sufficiently large $K$ and small $\eta$, $Z^-\ge R+\eta$ and the second inequality of \eqref{eq:change} each fail with probability $O(M^{-1})$. Intersect these two events of high probability with $\{S=n\}$, apply \eqref{eq:local}, change measure, and use \eqref{eq:direct}. This gives
\begin{align*}
 \limsup\frac{-\log\pstar}{M}
 \le t_*R'+v_*\lambda-\Lambda(t_*,v_*)+\eta .
\end{align*}
Let $\eta\downarrow0$ and $R'\downarrow R$, using continuity of the finite convex exponent on $(C,S_\lambda)$. This~proves~\eqref{eq:fixedsucc}.

\subsection{Strict Increase of Both Exponents Under Conditioning}

Setting $v=0$ in both exponent formulas recovers the exponents for independent Poisson sampling. To prove strict improvement, we examine how each objective varies with $v$ near zero.

For $0<R<C$, compactness of $\U$ and $p_0>0$ ensure that~\eqref{eq:err} has a maximizer $(u,t)$. Evaluating the derivative at zero for a capacity-achieving input shows that the exponent is positive, so $t>0$. The sequence $f_j(u)$ is nonconstant and nondecreasing. The covariance of $N$ and $2^{-tf_N(u)}$ is strictly negative, so the tilt lowers the mean below $\lambda$. At $v=0$ the derivative of the objective in~\eqref{eq:fixederr} with respect to $v$ equals $\lambda$ minus this tilted mean. Taking a sufficiently small positive $v$ therefore strictly increases the objective.

For $C<R<S_\lambda\le S_*$, let $t>0$ attain the correct-decoding exponent for independent Poisson counts. Since $S_\lambda>0$, we have $\Lambda(t,0)>0$. Every active profile gives a nonconstant sequence because $f_0=0$. By the same covariance argument, the upward tilt raises its mean strictly above $\lambda$. By compactness, the minimum of these means is still strictly greater than $\lambda$ and equals the left derivative of $\Lambda(t,\cdot)$ at zero. A sufficiently small negative $v$ thus strictly increases the objective in~\eqref{eq:fixedsucc}.\qed

\Needspace{7\baselineskip}
\section{Examples and Consequences}\label{app:cases}

\subsection{Two Reasons the Averaging Formula Can Overestimate Capacity}
The two conditions in Corollary~\ref{cor:average} can fail separately. The first example concerns the choice of the input distribution. The second concerns the single-read constraint for pooled reads.

\Needspace{4\baselineskip}
\begin{example}[Incompatible maximizing inputs for different read counts]\label{ex:asym}
Inputs 0 and 1 reproduce themselves. Input 2 produces a fair bit. Let $p_1=3/4$, $p_2=1/4$. For fixed $z=P(2)$, symmetry and concavity allow an equal split of the remaining mass. The first output is uniform and two reads disagree with probability $z/2$. Thus
\[
 u_1=1-z,\qquad u_2=1+h_2(z/2)-2z .
\]
Maximizing $3u_1/4+u_2/4$ over $z$ gives $z=2/1025$ and $T_1=1+\tfrac14\log(1025/1024)$. Optimizing separately, $u_2$ attains $c_2=1+\log(17/16)$ at $z=2/17$, whereas $u_1$ is maximized only at $z=0$. Thus even at $r=0$ we have $T_1<(3c_1+c_2)/4$. By~\eqref{eq:gates},
\begin{align*}
 r_{\Grp}&=(4T_1-c_2)/3\simeq0.971315,\\
 r_{\Pool}&=1-h_2(1/1025)\simeq0.988836 .
\end{align*}
Choose $r=0.98$ between the two thresholds. With grouping, keeping only the term for read count $2$ attains $\CG=(c_2-r)/4\simeq0.026866$. With pooling, $\CP=T_1-r\simeq0.020352$.
\end{example}

\Needspace{4\baselineskip}
\begin{example}[A rate loss due to the single-read constraint]\label{ex:double}
For a binary erasure channel with erasure probability $1/2$, the uniform distribution attains all $c_j=1-2^{-j}$. If every strand is read twice and $r=2/5$, then $c_2-r=7/20$, whereas $2(c_1-r)=1/5$. Thus the first condition in~\eqref{eq:criter} holds and the second fails. In this case
\begin{equation}\label{eq:double}
 C_{\rm av}=\CG=\frac7{20},\qquad
 \CP=\frac15,\qquad \Delta=\frac3{20}.
\end{equation}
For $M$ uniform draws with replacement and $r=1/2$, the limiting count law is $\Pois(1)$. The same channel has $\CP=0$ and
\begin{align}
 \CG=T_1-mr
 &=1-e^{-1/2}-\tfrac12(1-e^{-1})\nonumber\\
 &=\tfrac12(1-e^{-1/2})^2>0 .\label{eq:binary}
\end{align}
\end{example}

\Needspace{8\baselineskip}
\subsection{Read Allocation and Reliability}

\Needspace{4\baselineskip}
\begin{example}[Quaternary erasure channel]\label{ex:intro}
For the channel in Fig.~\ref{fig:rates} at $r=0.8$, the optimal group size in Proposition~\ref{prop:alloc} is $k=2$. At mean coverage $1$, reading every strand once gives both receivers $0.2$ bits per base. Reading each strand either zero or two times with equal probability raises the grouped capacity to $0.35$ bits per base and leaves the pooled capacity at $0.2$. Table~\ref{tab:coverage} compares four sampling laws at mean coverage $2$.

For pooled reads $d_j^\star=\min\{[2(1-2^{-j})-0.8]_+,0.2j\}$. Since the line $0.2j$ is reached at $j=2$, $S_2=0.4$ for a fixed total of $2M$ draws. For independent $\Pois(2)$ counts, $S_*=1.2$. The two sampling rules give the same $\CP\simeq0.39838$. At $R=0.45$, Theorems~\ref{th:exp} and~\ref{th:fixed} give
\[
 \pstar=
 \begin{cases}
  2^{-\Theta(M)} &\text{independent Poisson counts},\\
  2^{-\Theta(ML)} &\text{fixed total of }2M\text{ draws}.
 \end{cases}
\]
The read counts explain the different decay rates. Under independent sampling, every strand is read exactly three times with probability $p_3^M$, in which case the pooled capacity is $0.6$. With a fixed total of $2M$ reads, the single-read constraint bounds the average contribution by $0.4$ for every allocation of the reads. The grouped capacity exceeds $0.45$ under both sampling laws.
\end{example}

\begin{table}[!htbp]
\setlength{\abovecaptionskip}{0pt}
\setlength{\belowcaptionskip}{8pt}
\centering
\caption{Capacities and grouping gain for four sampling laws on a quaternary erasure channel with erasure probability $1/2$, mean coverage two, and $r=0.8$. Rates are in bits per written base.}\label{tab:coverage}
\renewcommand{\arraystretch}{1.20}
\begin{tabular*}{0.94\linewidth}{@{\extracolsep{\fill}}lrrr@{}}\toprule
Sampling law & $\CG$ & $\CP$ & $\CG-\CP$\\\midrule
Two reads per strand & 0.70000 & 0.40000 & 0.30000\\
Zero or four, with equal probability & 0.53750 & 0.40000 & 0.13750\\
Independent $\Pois(2)$ counts & 0.57251 & 0.39838 & 0.17413\\
$2M$ uniform draws with replacement & 0.57251 & 0.39838 & 0.17413\\
\bottomrule\end{tabular*}
\end{table}

\Needspace{4\baselineskip}
\begin{example}[Effect of a fixed total on the error exponent]\label{ex:budget}
On a noiseless quaternary channel with $r=0.8$ and mean coverage two, a uniform input gives $f_j=1.2\ind_{\{j>0\}}$ for both receivers. At $R=0.6$ the critical occupied fraction is $a=R/1.2=1/2$. For independent counts the optimal tilt changes the occupied fraction from $p=1-e^{-2}$ to $a$. Thus $\Ee=D(\mathrm{Bern}(a)\|\mathrm{Bern}(p))\simeq0.54759$. With a fixed total, the tilt in \eqref{eq:fixederr} also changes the conditional law on positive counts to a zero-truncated Poisson law with parameter $\theta$ satisfying $a\theta/(1-e^{-\theta})=2$. Its divergence gives
\[
 E_{\rm e}^{\rm fix}=\Ee+2\log(\theta/2)
     +a\log\frac{e^2-1}{e^\theta-1}\simeq1.01387 .
\]
\end{example}

\Needspace{8\baselineskip}
\subsection{A Gain That Persists at High Mean Coverage}

\Needspace{4\baselineskip}
\begin{example}[Deletion channel]\label{ex:deep}
Let the quaternary deletion channel have survival probability $\epsilon=10^{-4}$. Take $r=0.3\epsilon$. For every fixed $\lambda>0$ both capacities are positive, and
\begin{equation}\label{eq:largegap}
 \lim_{\lambda\to\infty}\Delta_\lambda(r)
 \ge 0.3-2\cdot254\cdot10^{-4}-24/255>0.155 .
\end{equation}
To show $c_1>r$, draw $n$ letters uniformly subject to consecutive letters being different. Repeat each letter $l=35000$ times and collapse adjacent equal letters in the trace. A lost run can cause at most one additional merger. Hence the resulting subsequence omits at most twice the number of lost runs, with expected missing fraction at most $2e^{-3.5}<1/16$. By concavity, describing the missing positions and their values costs at most $n(h_2(1/16)+2/16)$ bits of entropy. Since the input entropy is $2+(n-1)\log3$, letting $n\to\infty$ yields
\[
 c_1\ge\frac{\log3-h_2(1/16)-2/16}{35000}>r .
\]

We also need to bound the input entropy under the single-read constraint. For a block of length $a$, let $\widehat P$ be its type. The number of surviving symbols $J\sim\Bin(a,\epsilon)$ is independent of the input. Given $J=1$ and the input, the surviving symbol has law $\widehat P$. When $J\ge2$, the output provides at most $2J\le2J(J-1)$ bits of information. On the other hand, the counts of the first three symbols and the index of the input within its type class determine the entire input block.~Hence
\begin{align*}
 v_{1,a}(P_a)&\le\epsilon(2-\E H(\widehat P))+2(a-1)\epsilon^2,\\
 H(P_a)/a&\le\E H(\widehat P)+3\log(a+1)/a .
\end{align*}
For $v_{1,a}\ge r$, choose $a=255$ and substitute into \eqref{eq:large} to get \eqref{eq:largegap}. More generally, $l=\lceil3.5/\epsilon\rceil$ and $a=\lceil\epsilon^{-1/2}\rceil$ give a lower bound $0.3-o(1)$ as $\epsilon\downarrow0$ after the storage and coverage limits.
\end{example}

\Needspace{8\baselineskip}
\subsection{A Pool With a Fixed Number of Strands}

\Needspace{4\baselineskip}
\begin{example}[One hundred strands]\label{ex:hundred}
When $M=100$ and each strand is read twice, $K_{M,2}=199!!$ and $\log K_{M,2}\simeq620.616$ bits. For $L=100$ and $\delta=10^{-3}$, allowing an increase of $\delta$ in the error probability gives a rate loss of at most $0.06306$ bits per base by~\eqref{eq:subcode}.

Now keep $M=100$ fixed, let $L\to\infty$, and use independent $\Pois(2)$ counts and quaternary erasures of probability $1/2$. Under either observation the $0.01$-capacity is $z=7181/6400=1.12203125$. Uniform input maximizes every coordinate, so $Z$ is the average of $2(1-2^{-N_i})$. After multiplication by $512$, each summand is the integer $1024-2^{10-j}$ for $j\le10$ and lies between $1023$ and $1024$ for $j>10$. Convolving the two bounding laws $100$ times with downward rounding of the probability masses and assigning the omitted mass to the adverse tail gives
\begin{align*}
 \Pr(Z<z)&\le0.009985490<0.01,\\
 \Pr(Z\le z)&\ge0.010005941>0.01 .
\end{align*}
The jump at $z$ fixes the quantile in \eqref{eq:quantile}.
\end{example}

\section{Capacity Bounds for a Mixed Read Channel}\label{app:ids}

Consider the quaternary channel of Section~\ref{sec:mixed} with $d=t=10^{-3}$, $s=0.1$, and $N\sim\Pois(2)$. Revealing the deletion and insertion locations gives an upper bound on each capacity. The entropy of the locations bounds the loss when they are hidden. We use both estimates to locate the onset of the grouping gain.

\subsection{Information With and Without Alignment}

Let $S_\ell$ be the mutual information between a uniform input symbol and $\ell$ conditionally independent outputs of the substitution channel, with $S_0=0$. Revealing all deletion and insertion indicators aligns the surviving symbols and identifies the independently appended ones. By symmetry the uniform input achieves capacity with this information. Let $U_j$ be the capacity with alignment and $H_0$ the entropy of the indicators at one position in one read. Denote by $D_j$ the lower bound obtained using at most $j$ reads. Specifically, let
\begin{align}
 U_j&=\sum_{\ell=0}^j\binom j\ell (1-d)^\ell d^{j-\ell}S_\ell,\nonumber\\
 H_0&=h_2(d)+h_2(t),\qquad
 D_j=\max_{0\le k\le j}(U_k-kH_0).\label{eq:masks}
\end{align}
Every limiting profile satisfies $u_j\le U_j$. For i.i.d. uniform inputs, hiding the indicators of $k$ reads costs at most $kH_0$ bits per input symbol. Thus $u_j\ge u_k\ge U_k-kH_0$ for every $k\le j$. Maximizing over $k$ gives $u_j\ge D_j$ for all $j$ under the same input law. Substituting $D$ and $U$ into~\eqref{eq:groupedbranch} and~\eqref{eq:branches} yields lower and upper bounds, respectively, on both capacities.

\subsection{Bounds on the Onset of the Grouping Gain}

Define $E_0=\sum_jp_j(U_j-D_j)$. For any $u\in\mathcal O$, comparison with i.i.d. uniform inputs gives $\sum_jp_j(U_j-u_j)\le E_0$. If $m_k<m$, the omitted terms include $j=1$, so $m-m_k\ge p_1$. Since $U_j\ge U_1$ for $j\ge1$, we have
\[
 T_1-T_k\ge\sum_{1\le j<k}p_jU_j-E_0,\qquad r_\Grp\ge U_1-E_0/p_1.
\]
We next bound $r_\Pool$. Choose a sequence of block input laws whose profiles converge to $u\in\mathcal O$. Pass to a subsequence along which the mutual information with the indicators revealed also converges for each $j$, and denote its limit by $\widetilde u_j$. Write $\delta_j=U_j-u_j$ and $\widetilde\delta_j=U_j-\widetilde u_j$. Then
\begin{align}
 0\le\widetilde\delta_j&\le\delta_j\le\widetilde\delta_j+jH_0,\nonumber\\
 \widetilde\delta_\ell&\le\widetilde\delta_j\quad(1\le\ell\le j).\label{eq:deficit}
\end{align}
For the second line, let $A_i$ denote the first $\ell$ aligned outputs at position $i$ and $B_i$ the next $j-\ell$. The aligned channel is memoryless across positions, so
\[
 I(X^b;B^b\mid A^b)\le\sum_{i=1}^b I(X_i;B_i\mid A_i)
                      \le b(U_j-U_\ell).
\]
The first inequality follows by subadditivity of conditional entropy and independence given the input. For the second, $H(B_i\mid A_i)$ is concave in the input law and $H(B_i\mid A_i,X_i)$ is linear. By symmetry the difference is maximized at the uniform law. Dividing by $b$ and passing to the limit proves \eqref{eq:deficit}.

Let $J=2U_1-U_2$. For $j\ge2$ we have $\delta_j\ge\delta_1-H_0$. Summing over positive counts gives $m\delta_1\le E_0+(m-p_1)H_0$. Hence $2u_1-u_2=J-2\delta_1+\delta_2\ge J-\delta_1-H_0$. In the opposite direction, apply data processing separately to the two aligned reads and use \eqref{eq:concavity}. This gives
\begin{align*}
 2u_1-u_2&\le 2\widetilde u_1-\widetilde u_2\\
 &=J-2\widetilde\delta_1+\widetilde\delta_2
 \le J+E_0/m_2 ,
\end{align*}
since $\delta_j\ge\widetilde\delta_2$ for $j\ge2$. As $p_2>0$, maximizing over $\mathcal O$ gives
\begin{equation}\label{eq:idsr}
 J-\frac{E_0+(m-p_1)H_0}{m}-H_0\le r_\Pool\le J+\frac{E_0}{m_2}.
\end{equation}

\subsection{Numerical Evaluation}

For a histogram $k_0+\cdots+k_3=\ell$ set $a_i=(1-s)^{k_i}(s/3)^{\ell-k_i}$. Conditioning on input zero and collecting outputs with the same histogram gives
\[
 S_\ell=\sum_{k_0+\cdots+k_3=\ell}
 \frac{\ell!}{\prod_i k_i!}\,a_0\log\frac{4a_0}{\sum_i a_i}.
\]
We truncate at $j=13$ and bound the residual Poisson mass by $3\cdot10^{-8}$. A tail term costs at most two bits per symbol. For the logarithms we scale to $1\le x\le2$ and use the series for $2\operatorname{arctanh}((x-1)/(x+1))$ with a geometric remainder bound. For $e^{-2}$ we cube alternating Taylor bounds for $e^{-2/3}$. Rational arithmetic and outward rounding give $E_0<0.045286$, $r_\Grp>1.2038$,~and
\[
 0.916813448\le r_0=r_\Pool\le1.083914830 .
\]
The same calculation gives $1.34832<c_1<1.37114$ and $\Delta(c_1)\in[0.24118,0.30003]$. By Theorem~\ref{th:many}, $c_*=2$. Table~\ref{tab:ids} gives bounds at four values of $r$. At $r=0.90$ the two capacities coincide. At $r=1.00$ the lower bound on the gain is zero and the upper bound is positive, so these bounds do not establish strict separation. At $r=1.25$ both capacities are positive and strictly different. At $r=1.40$, the value of $r$ exceeds $c_1$, and only the grouped capacity is positive.

\begin{table}[!htbp]
\setlength{\abovecaptionskip}{0pt}
\setlength{\belowcaptionskip}{8pt}
\centering
\caption{Bounds on the capacities and grouping gain for a quaternary channel with deletion and insertion probabilities $0.001$, conditional substitution probability $0.1$, and independent $\Pois(2)$ read counts. Rates are in bits per written base.}\label{tab:ids}
\renewcommand{\arraystretch}{1.20}
\begin{tabular*}{0.94\linewidth}{@{\extracolsep{\fill}}cccc@{}}\toprule
$r$ & $\CG$ & $\CP$ & $\Delta$\\\midrule
$0.90$ & $[0.64238,0.68767]$ & $=\CG$ & $0$\\
$1.00$ & $[0.55591,0.60121]$ & $[0.55591,0.60121]$ & $[0,0.04529]$\\
$1.25$ & $[0.33974,0.38504]$ & $[0.19619,0.24165]$ & $[0.09809,0.18884]$\\
$1.40$ & $[0.22403,0.26315]$ & $0$ & $=\CG$\\\bottomrule
\end{tabular*}
\end{table}

\FloatBarrier
\Needspace{9\baselineskip}
\section*{Acknowledgment}
\addcontentsline{toc}{section}{Acknowledgment}
\noindent\textit{Author contributions.} \mbox{Guanjin~Qu} conceived and formulated the central research question. \mbox{Guanjin~Qu} and \mbox{Zixin~Zhang} jointly established the theoretical results, completed the mathematical proofs, and wrote the manuscript. \mbox{Huaming~Wu}, the corresponding author, provided research resources and funding and reviewed the manuscript.

\smallskip
\noindent\textit{AI assistance.} The authors used OpenAI Codex to assist with parts of the proofs and the preparation of the manuscript.

\Needspace{7\baselineskip}
\pdfbookmark[1]{References}{references}
\begingroup
\small
\bibliographystyle{IEEEtran}
\bibliography{references_IEEE_TIT}
\endgroup

\end{document}